\documentclass{IEEEtran}

\usepackage{amsmath}
\usepackage{amssymb}
\usepackage{amsfonts}
\usepackage{mathtools}
\usepackage{mathrsfs}
\usepackage{graphicx}
\usepackage{textcomp}
\usepackage{xcolor}
\usepackage{booktabs}
\usepackage{bm}

\usepackage{tikz}
\usetikzlibrary{arrows.meta,positioning}
\definecolor{revblue}{RGB}{0,65,185}
\definecolor{panelblue}{RGB}{239,246,255}

\usepackage{amsthm}

\newtheorem{definition}{Definition}

\newtheorem{proposition}{Proposition}

\newtheorem{example}{Example}

\usepackage[bottom]{footmisc}
\usepackage{algorithmic}
\usepackage{algorithm}
\usepackage{comment}
\newboolean{showcomments}
\setboolean{showcomments}{true}

\newcommand{\fliu}[1]{\ifthenelse{\boolean{showcomments}}
        { \textcolor{red}{(FL:  #1)}}{}}
\newcommand{\xpeng}[1]{\ifthenelse{\boolean{showcomments}}
        { \textcolor{blue}{(XP:  #1)}}{}}
 \newcommand{\xru}[1]{\ifthenelse{\boolean{showcomments}}
        { \textcolor{violet}{(XR:  #1)}}{}}  
        
\usepackage[colorlinks=true,
            linkcolor=cyan,
            urlcolor=cyan,
            citecolor=cyan,
            anchorcolor=cyan]{hyperref}

\newcommand{\regionmark}[1]{\tikz[baseline=(r.base)]\node[draw,circle,inner sep=0pt,minimum size=3.6mm,font=\scriptsize\bfseries] (r) {#1};}

\title{
Stability Assessment Fidelity of EMT Simulations under Critical Damping Adjustment
}
\author{
Xiaoyu Peng,
Xi Ru,
Zhongze Li,
Feng Liu, ~\IEEEmembership{Senior~Member,~IEEE}
\thanks{Xiaoyu Peng, Xi Ru, Zhongze Li, and Feng Liu are with the Department of Electrical Engineering, Tsinghua University, and the State Key Laboratory of Power System Operation and Control, China (email: pengxy19@tsinghua.org.cn, thu.ruxi@gmail.com, lizz24@mails.tsinghua.edu.cn, lfeng@tsinghua.edu.cn).}
}

\begin{document}
\maketitle

\begin{abstract}
Electromagnetic transient (EMT) simulation plays an increasingly important role in power-system stability assessment. Since switching events in converter-interfaced resources can cause numerical oscillations, practical EMT solvers usually use critical damping adjustment (CDA) to suppress them. However, CDA also introduces artificial numerical damping that can mask physical instabilities. Specifically, CDA is implemented by replacing a trapezoidal-rule (TR) step around a switching discontinuity with two backward-Euler (BE) half-steps. Repeated activations can, therefore, accumulate damping and reverse the simulated stability classification. In this regard, this paper quantifies the cumulative modal damping induced by CDA and derives the corresponding hyperstability boundary. It further reveals how CDA affects system-level stability assessment through two hidden pathways: global CDA across all regions modifying boundary-information exchange, and converter-mediated power redistribution changing the response of coupled devices and triggering nonlinear operating-mode transitions.
For closed-source EMT solvers, we develop an assessment workflow for black-box solvers that combines damping-ratio screening, targeted time-step refinement, and modal-growth-rate extrapolation. The proposed method estimates physical modal stability using a small number of large-step simulations. It requires neither fine-step reference simulations nor access to internal solver information, making it suitable for system operators using commercial solvers.
\end{abstract}


\section{Introduction}
The rapid integration of converter-interfaced resources is changing the timescales and stability characteristics of power systems. Compared with conventional electromechanical simulation, electromagnetic transient (EMT) simulation retains fast converter and network dynamics and is therefore increasingly used as a high-fidelity reference for stability assessment \cite{Grogan2025EMT}. 
This role is especially important in converter-dominated systems, where switching devices and fast control loops coexist and interact with slower electromechanical dynamics \cite{Mahseredjian2023EMTP}.

EMT simulation fidelity depends not only on physical models but also on numerical solvers. Since the original EMTP formulation \cite{Dommel1969}, differential equations have been converted into discrete-time algebraic equations through numerical integration. The trapezoidal rule (TR) is widely adopted for its second-order accuracy and $A$-stability, but may produce sustained numerical oscillations when state variables experience switching discontinuities \cite{MartiLin1989}. The critical damping adjustment (CDA) procedure, which is widely used in commercial EMT solvers, suppresses these oscillations by replacing one TR step with two backward-Euler (BE) half-steps around a discontinuity \cite{LinMarti1990}. Alternative integration schemes, including 2S-DIRK and compact formulations, as well as interpolation and re-initialization methods, have also been developed to improve oscillation suppression and switching-event accuracy \cite{Noda2009DIRK,Fu2018Comparison,Tant2018Accuracy,Na2023Interpolation,Lei2025Switching}
. From a stability perspective, common-quadratic-Lyapunov and passivity arguments provide sufficient conditions for CDA and related event treatments in strictly passive switched networks \cite{Zhao2021Stability}. 
These studies primarily address numerical robustness: whether a simulation remains stable when the underlying physical system is stable. 

A different question is whether numerical integration preserves a physical instability when one is present, which is even more critical for system operators.
In \cite{Tzounas2022NumericalIntegration}, a matrix-pencil framework is developed to quantify modal distortion introduced by numerical integration, showing that BE can substantially overdamp a generator electromechanical mode and suppress the corresponding post-fault rotor-speed oscillations. BE has also been used in long-term power-system simulations to filter fast stable oscillations \cite{Fabozzi2009Hyperstability}. These results show that numerical damping can suppress physical dynamics, but do not establish when it can reverse a stability classification.
The more serious consequence arises when a physical mode is weakly unstable: numerical damping may cause its discrete-time trajectory to decay, concealing the underlying instability. This failure mode, often termed \textit{hyperstability}, has been reported in power-system simulation with BE \cite{Gharebaghi2023Hyperstability} and saturation nonlinearity \cite{Gangopadhyay2024BEM}. However, these studies consider BE as the integration method, whereas practical EMT solvers generally retain TR and invoke CDA around switching discontinuities. For this intermittent treatment, the cumulative damping depends on the CDA activation frequency, time step, and modal frequency, and its stability-reversal boundary remains an open problem.

Beyond its mode-wise numerical damping, CDA can also alter the response of devices that are not directly associated with the switching event. In partitioned EMT solvers, a switching event in one region may trigger global CDA \cite{Mahseredjian2014EMTPSimulationOptions}, applying BE updates to other regions and changing the boundary information exchanged between them. Separately, converter dynamics can reshape the power-angle relationship governing generator transient stability \cite{HeGeng2021TransientStabilityIBG}. Numerical damping in converter-side modes can alter converter power injection; network coupling then redistributes power among connected devices, while small trajectory changes may shift nonlinear operating-mode transitions. These indirect pathways can therefore affect system-level stability assessment, but their mechanisms and magnitudes remain unclear.
For transmission system operators, these gaps give rise to two practical questions: 1) Stability-assessment fidelity: \emph{How can CDA affect stability results through numerical damping?} 2) Assessment with closed-source solvers: \emph{When the effect is determinative, how can we identify and mitigate it using the commercial EMT solver whose CDA and event-handling implementation is generally inaccessible?}

This paper aims to answer these two questions. The contributions are threefold:
\begin{itemize}
    \item \textbf{Explicit conditions of EMT stability-fidelity distortion.} We derive the cumulative modal damping induced by CDA in EMT simulations and establish an explicit hyperstability boundary. The leading-order damping relation \eqref{eq:cda_scaling} and the approximate reversal boundary \eqref{eq:false_region_scaling} expose the roles of CDA activation frequency, time step, modal frequency, and physical damping. 
    \item \textbf{Propagation and amplification mechanism of numerical errors.}
    We further clarify both indirect system-level pathways: global CDA across EMT regions and converter-mediated power redistribution, which alters coupled-device responses and nonlinear operating-mode transitions.
    \item
    \textbf{Non-intrusive CDA-aware stability-assessment workflow.} We develop a workflow for closed-source EMT solvers, combining numerical damping identification and damping-ratio screening with targeted time-step refinement and modal-growth-rate extrapolation. It estimates physical modal stability without requiring access to or modification of the solver's CDA implementation, while reserving additional simulations for cases flagged by the screening stage.
\end{itemize}

The remainder of this paper is organized as follows. Section~\ref{sec:emt_algorithms} presents the numerical damping properties of the general $\theta$-scheme. Section~\ref{sec:cda_hyperstability} derives the cumulative damping and hyperstability conditions induced by CDA and develops a time-step extrapolation procedure. Section~\ref{sec:propagation} examines the indirect system-level effects of CDA through global updates across EMT regions and converter-network coupling. Section~\ref{sec:operational_guidelines} presents the operator-oriented screening and refinement workflow. Section~\ref{sec:case_studies} validates the analysis using an RLC circuit, detailed converter-generator models, and a practical grid model. Finally, Section~\ref{sec:conclusion} concludes the paper.

\section{EMT Algorithms and Their Damping Characteristics}
\label{sec:emt_algorithms}
Numerical integration discretizes system dynamics, so the growth or decay of a simulated mode depends on both the physical mode and the integration rule. We quantify this effect using a local frozen-time linearization along a nominal trajectory.

\subsection{Converter-Interfaced System Model}
Consider a nonlinear dynamical system $\dot{x}=f(x,t)$, $x\in\mathbb{R}^{n}$, and let $x_0(t)$ be a nominal trajectory satisfying $\dot{x}_0=f(x_0,t)$. Its variational dynamics are $\Delta\dot{x}={\partial f(x_0,t)}/{\partial x}\cdot\Delta x$.
At a given instant $t_0$, freezing the Jacobian at $(x_0(t_0),t_0)$ gives the local modal eigenvalues $\lambda=\sigma+\mathrm{j}\omega\in
\operatorname{eig}\!\left({\partial f(x_0,t_0)}/{\partial x}\right).$
Here, $\sigma=\Re(\lambda)$ is the modal growth rate and $\omega=\Im(\lambda)$ is the modal angular frequency. Thus, $\sigma<0$ and $\sigma>0$ indicate locally decaying and growing modes, respectively. 

Under this local frozen-time approximation, the corresponding modal component is governed by the scalar test equation
\begin{equation}
\dot{z}=\lambda z.
\end{equation}

\subsection{$\theta$-Scheme Discretizations}
\begin{definition}[$\theta$-scheme]
Given a time step $h>0$ and $\theta\in[0,1]$, the $\theta$-scheme for discrete integration is
\begin{equation} x_{k+1}=x_k+h\big[(1-\theta)f(x_k,t_k)
 +\theta f(x_{k+1},t_{k+1})\big].
\end{equation}
\end{definition}
For the test equation, one step gives $z_{k+1}=R_\theta(h\lambda)z_k$ with
\begin{equation} R_\theta(h\lambda)
 =\frac{1+(1-\theta)h\lambda}{1-\theta h\lambda}.
 \label{eq:Rtheta}
\end{equation}
Typical standard cases are the BE and TR methods, as shown below.

\begin{itemize}
    \item The BE method uses $\theta=1$ and the implicit update equation $x_{k+1}=x_k+hf(x_{k+1},t_{k+1})$ with $R_{\rm BE}(h\lambda)=1/(1-h\lambda)$.
    \item The TR method uses $\theta=1/2$ and the implicit update equation $x_{k+1}=x_k+h[f(x_{k},t_{k})+f(x_{k+1},t_{k+1})]/2$ with $R_{\rm TR}(h\lambda)=(1+h\lambda/2)/(1-h\lambda/2)$.
\end{itemize}
Within this local frozen-time approximation, $\lambda$ is held constant over the considered integration window, so the amplification factor applies at each step of the corresponding modal model.

\subsection{Stability Region and Numerical Damping}
The magnitude of $R_\theta$ determines whether a mode grows or decays in the numerical trajectory. Even when the stability sign is preserved, $|R_\theta|$ may change the observed growth rate. For the fixed modal eigenvalue $\lambda$, iterating \eqref{eq:Rtheta} over $k$ steps, with $t_k=kh$, gives
\begin{equation}
 |z_k|=|R_\theta(h\lambda)|^k|z_0|
 =\exp\!\left(\frac{\ln|R_\theta(h\lambda)|}{h}t_k\right)|z_0|.
\end{equation}
Thus, the discrete trajectory has an exponential envelope with the equivalent growth rate $\hat\sigma_\theta=\ln|R_\theta|/h$. Comparing it with the exact modal envelope $|z(t)|=\exp(\sigma t)|z_0|$ over the same interval shows that $\sigma-\hat\sigma_\theta$ is the modal decay-rate change introduced by numerical integration.

\begin{proposition}[$\theta$-scheme stability and damping]
\label{prop:theta_scheme_stability_damping}
For $\lambda=\sigma+\mathrm{j}\omega$, the $\theta$-scheme is numerically stable, i.e., $|R_\theta(h\lambda)|<1$, if and only if
\begin{equation} 2\sigma+(1-2\theta)h(\sigma^2+\omega^2)<0.
 \label{eq:theta_stability}
\end{equation}
Define the equivalent numerical growth rate and the additional modal decay rate introduced by the integration method as
\begin{equation} \hat\sigma_\theta=\frac{1}{h}\ln|R_\theta(h\lambda)|,
 \qquad d_\theta=\sigma-\hat\sigma_\theta.
 \label{eq:num_damping_def}
\end{equation}
For a purely oscillatory mode $\lambda=\mathrm{j}\omega$,
\begin{equation}\begin{aligned}
 d_\theta(\omega,h)=\frac{1}{2h}\ln\!\frac{1+\theta^2h^2\omega^2}
 {1+(1-\theta)^2h^2\omega^2}=\Big(\theta-\frac12\Big)h\omega^2+O(h^3\omega^4).
\end{aligned}
 \label{eq:theta_damping}
\end{equation}
\end{proposition}
\begin{proof}
{See Appendix~\ref{app:proofs} of the online version \cite{Peng_Supplementary_2026}.}
\end{proof}

Thus, $d_\theta$ is a signed modal decay-rate correction (in $\mathrm{s}^{-1}$). $d_\theta>0$ means that numerical integration shifts the modal growth rate toward decay. The corresponding damping-ratio change under repeated CDA activations is derived in Proposition~\ref{prop:cda_damping_ratio}.

For TR $\theta=1/2$, the numerical stability region is exactly the continuous-time left-half plane and thus has $d_{\rm TR}=0$ for $\sigma=0$.
For $\theta>1/2$, it extends into the right-half plane, revealing the possibility of hyperstability. Therefore, BE $\theta=1>1/2$ satisfies
\begin{equation} d_{\rm BE}(\mathrm{j}\omega)
 =\frac{1}{2h}\ln(1+h^2\omega^2)
 \approx \frac{h\omega^2}{2},
 \label{eq:be_damping}
\end{equation}
so its artificial damping grows rapidly with modal frequency. 

These modal quantities are defined at a fixed operating point. In the nonlinear EMT cases, the resulting system-level effects are assessed directly from the simulated trajectories and power exchanges.

\section{CDA-Induced Hyperstability}
\label{sec:cda_hyperstability}

\subsection{CDA Procedure in Practical EMT Simulation}
TR is widely used as the normal integration rule in commercial EMT simulation because it is second-order accurate and, as shown above, does not damp purely oscillatory modes. 
However, converter-interfaced resources usually undergo switching events, topology changes, limiter actions, or other model discontinuities.
At these instants, TR can produce persistent numerical oscillations. 
The CDA technique is usually introduced to suppress them by replacing one TR step of length $h$ with two BE half-steps of length $h/2$, and returning to TR after the discontinuity is cleared. If model switching recurs, CDA is repeatedly activated.

For one CDA activation, the modal amplification over the same physical interval $h$ is
\begin{equation} R_{\rm CDA}(h\lambda)
 =R_{\rm BE}^{2}(h\lambda/2)
 =\left(1-\frac{h\lambda}{2}\right)^{-2}.
 \label{eq:Rcda}
\end{equation}
Hence CDA eliminates numerical oscillations, but each activation also injects BE-type artificial damping into the simulated physical dynamics. The cumulative effect depends on how often CDA is triggered.

\subsection{CDA Frequency, Numerical Damping, and Hyperstability}
{For a locally frozen mode $\dot z=\lambda z$, consider $N_e$ nonoverlapping CDA activations over an observation interval of length $T$. At activation $e$, a TR step over $h=\delta_{e,1}+\delta_{e,2}$ is replaced by two BE steps of lengths $\delta_{e,1}$ and $\delta_{e,2}$, while all other updates are identical in the compared trajectories.}

\begin{proposition}[{Event-resolved CDA damping}]
\label{prop:event_cda_damping}
{The equivalent eigenvalue shift relative to the all-TR trajectory is}
\begin{equation}
{
\Delta\lambda_{\rm CDA}^{\rm evt}
=\frac{1}{T}\sum_{e=1}^{N_e}
\operatorname{Log}\!\left[
\frac{R_{\rm BE}(\delta_{e,1}\lambda)
R_{\rm BE}(\delta_{e,2}\lambda)}
{R_{\rm TR}(h\lambda)}
\right].
}
\label{eq:cda_event_shift}
\end{equation}
For $\max_e|\lambda|h\ll1$, define
\begin{equation}
{
\kappa_{\rm evt}
=\frac{1}{2T}\sum_{e=1}^{N_e}
(\delta_{e,1}^2+\delta_{e,2}^2).
}
\label{eq:kappa_evt}
\end{equation}
{Then}
\begin{equation}
{
\begin{aligned}
\Delta\lambda_{\rm CDA}^{\rm evt}
&=\kappa_{\rm evt}\lambda^2
+O\!\left(\frac{|\lambda|^3}{T}\sum_eh^3\right),\\
d_{\rm CDA}^{\rm evt}(\omega)
&=\kappa_{\rm evt}\omega^2
+O\!\left(\frac{\omega^4}{T}\sum_e
(\delta_{e,1}^4+\delta_{e,2}^4)\right).
\end{aligned}
}
\label{eq:cda_event_scaling}
\end{equation}
\end{proposition}
\begin{proof}
{See Appendix~\ref{app:proofs} of the online version \cite{Peng_Supplementary_2026}.}
\end{proof}

For uniform nominal-step activations, $\delta_{e,1}=\delta_{e,2}=h/2$ and $\nu_{\rm CDA}=N_e/T$, so
$\kappa_{\rm evt}={\nu_{\rm CDA}h^2}/{4}$ and $\Delta\lambda_{\rm CDA}^{\rm evt}
=\nu_{\rm CDA}\operatorname{Log}[R_{\rm CDA}(h\lambda)/R_{\rm TR}(h\lambda)]$.

For a three-phase two-level SPWM/SVPWM converter, the nominal activation frequency is $\nu_{\rm CDA}=3\times2\times f_{\rm sw}=6f_{\rm sw}$, where $f_{\rm sw}$ is the PWM carrier frequency. With $0\leq\nu_{\rm CDA}h\leq1$, the average numerical growth rate is the all-TR growth rate plus the event-level correction $\hat\sigma_{\rm eff}
=\ln|R_{\rm TR}(h\lambda)|/h
+\Re\{\Delta\lambda_{\rm CDA}^{\rm evt}\}$.
For $\lambda=\mathrm{j}\omega$, $|R_{\rm TR}|=1$, and the average CDA-induced numerical damping $d_{\rm CDA}(\omega)=-\Re\{\Delta\lambda_{\rm CDA}^{\rm evt}(\mathrm{j}\omega)\}$ is
\begin{equation}
\boxed{d_{\rm CDA}(\omega)
=\nu_{\rm CDA}\ln\!\left[1+\left(\frac{h\omega}{2}\right)^2\right]\\
\approx\frac{\nu_{\rm CDA}h^2\omega^2}{4}.}
\label{eq:cda_scaling}
\end{equation}
Equation~\eqref{eq:cda_scaling} is the uniform-event specialization of Proposition~\ref{prop:event_cda_damping}. Thus, the CDA procedure introduced locally to remove switching-induced numerical oscillations can accumulate into appreciable damping of a physical high-frequency mode.

\begin{proposition}[CDA-induced damping-ratio increase]
\label{prop:cda_damping_ratio}
Consider an underdamped oscillatory mode
$\lambda=-\zeta\omega_n+\mathrm{j}\omega_n\sqrt{1-\zeta^2}$,
where $\zeta$ is the damping ratio. If the mode is subject to repeated CDA activations at an average frequency $\nu_{\rm CDA}$ and $|h\lambda|\ll1$, the equivalent eigenvalue shift relative to all-TR integration is
\begin{equation}
\begin{aligned}
\Delta\lambda_{\rm eff}
&=\nu_{\rm CDA}\operatorname{Log}\frac{R_{\rm CDA}(h\lambda)}{R_{\rm TR}(h\lambda)}\\
&=-\nu_{\rm CDA}\operatorname{Log}\left(1-\frac{h^2\lambda^2}{4}\right)
\approx\frac{\nu_{\rm CDA}h^2\lambda^2}{4}.
\end{aligned}
\label{eq:slow_eig_shift}
\end{equation}
The corresponding first-order increase in damping ratio is
\begin{equation}
\boxed{\Delta\zeta_{\rm CDA}
\approx\frac{\nu_{\rm CDA}h^2\omega_n}{4}(1-\zeta^2).}
\label{eq:slow_damping_ratio}
\end{equation}
\end{proposition}
\begin{proof}
{See Appendix~\ref{app:proofs} of the online version \cite{Peng_Supplementary_2026}.}
\end{proof}

\begin{proposition}[CDA-induced hyperstability region]
\label{prop:cda_hyperstability}
Consider a physically unstable mode $\lambda=\sigma+\mathrm{j}\omega$ with $\sigma>0$. Under repeated CDA activation, it is observed as numerically stable if and only if
\begin{equation}\begin{aligned}
 &\left[(1+h\sigma/2)^2+(h\omega/2)^2\right]^{1-\nu_{\rm CDA}h}\\
 &\qquad <\left[(1-h\sigma/2)^2+(h\omega/2)^2\right]^{1+\nu_{\rm CDA}h}.
\end{aligned}
 \label{eq:false_region_exact}
\end{equation}
Near the imaginary axis, $0<\sigma\ll|\omega|$, the hyperstability boundary has the first-order approximation
\begin{equation} 0<\sigma<
 \nu_{\rm CDA}\!\left[1+\left(\frac{h\omega}{2}\right)^2\right]
 \ln\!\left[1+\left(\frac{h\omega}{2}\right)^2\right],
 \label{eq:false_region_firstorder}
\end{equation}
and further reduces, for $|h\omega|\ll1$, to
\begin{equation} \boxed{0<\sigma\lesssim\frac{\nu_{\rm CDA}h^2\omega^2}{4}.}
 \label{eq:false_region_scaling}
\end{equation}
\end{proposition}
\begin{proof}
{See Appendix~\ref{app:proofs} of the online version \cite{Peng_Supplementary_2026}.}
\end{proof}

It defines the CDA-induced hyperstability region immediately to the right of the imaginary axis, where the continuous-time mode is unstable ($\sigma>0$) while the EMT trajectory decays. Equation~\eqref{eq:false_region_scaling} shows that weakly unstable, high-frequency modes are most vulnerable, especially when CDA is activated frequently. Consequently, ``stable in EMT simulation'' is not automatically equivalent to physical stability when numerical damping is comparable to the physical modal growth rate.

\begin{figure}[htbp]
\centering
\includegraphics[width=0.7\linewidth]{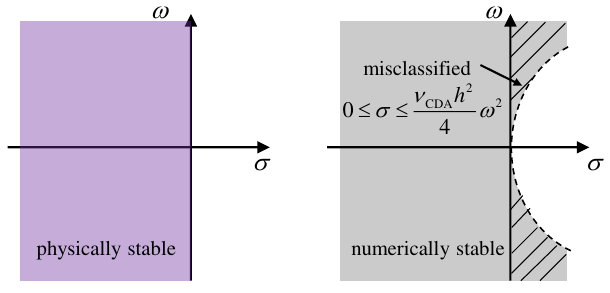}
\caption{Illustration of CDA-induced hyperstability. Note that the boundary is only valid as $|h\omega|\ll1$ and $|\sigma/\omega|\ll1$.}
\label{fig:hyperstability_illustration}
\end{figure}

\begin{example}
    Consider a typical electromagnetic oscillation mode $(\sigma, \omega, \nu_{\rm CDA})=(1, 2\pi\times100, 6000)$ with the simulation step $h=50~\mu$s.
    The physically unstable mode corresponds to a negative damping ratio of $-0.1592\%$.
    Then, $\sigma=1<\nu_{\rm CDA}h^2\omega^2/4=1.4802$ indicates CDA-induced hyperstability.
\end{example}

\subsection{Recovering Physical Stability Under Restricted EMT Solver Access}
The preceding analysis suggests that CDA-induced hyperstability can be mitigated by using CDA more cautiously. 
However, this is often unavailable in practice. 
Direct TR around discontinuities can excite numerical oscillations, and commercial EMT solvers usually do not expose such fundamental interfaces to customize the CDA strategy. 
Alternatively, reducing the time step $h$ is accessible as indicated by \eqref{eq:false_region_scaling}.
Nevertheless, blindly reducing the time step can impose a prohibitive computational burden. We therefore consider a different objective: rather than eliminating the numerical damping inside the solver, estimate it from several simulation tests.

Let $\hat\sigma_h$ denote the modal growth rate identified from an EMT trajectory obtained with time step $h$. The TR discretization itself contributes a second-order error to the modal growth rate. Combine it with the preceding CDA scaling law \eqref{eq:cda_scaling}
for a weakly unstable oscillatory mode. Hence, all numerical effects can be collected into
\begin{equation} \hat\sigma_h=\sigma+Ch^2+O(h^4).
 \label{eq:sigma_h_extrapolation}
\end{equation}
Repeating the same simulation with the halved step $h/2$ gives
\begin{equation} \hat\sigma_{h/2}=\sigma+\frac{C}{4}h^2+O(h^4).
 \label{eq:sigma_h2_extrapolation}
\end{equation}
The values of $\hat\sigma_{h}$ and $\hat\sigma_{h/2}$ can be approximated from the waveform using Prony or other modal-estimation algorithms.
Combining \eqref{eq:sigma_h_extrapolation} and \eqref{eq:sigma_h2_extrapolation} yields
\begin{equation} \boxed{\sigma
 \approx\frac{4\hat\sigma_{h/2}-\hat\sigma_h}{3}.}
 \label{eq:sigma_richardson}
\end{equation}
It therefore estimates the stability of the physical system without requiring the CDA activation frequency or the numerical-damping coefficient.
In particular, even if both finite-step simulations appear more strongly damped than the physical system, the sign provides a direct estimate of whether the corresponding physical mode is stable or unstable.

If the solver's underlying integration algorithm is unknown, the same idea still works without assuming the scaling law. Writing locally $\hat\sigma_h=\sigma+Ch^p+o(h^p)$ and performing simulations at $h$, $h/2$, and $h/4$ gives
\begin{equation} p\approx\log_2\left|
 \frac{\hat\sigma_h-\hat\sigma_{h/2}}
 {\hat\sigma_{h/2}-\hat\sigma_{h/4}}
 \right|,
 \qquad
 \sigma\approx
 \frac{2^p\hat\sigma_{h/4}-\hat\sigma_{h/2}}{2^p-1},
 \label{eq:sigma_unknown_order}
\end{equation}
so $\sigma$ can be inferred from the three EMT simulation tests.

By using these extrapolations, we can achieve the accuracy of damping estimations similar to that of small-step EMT simulations, while requiring only two or three large-step simulations.
The result is useful in operators' scenario screening since EMT simulations are generally time-consuming.

\section{Propagation of CDA's Impact to System-Level Stability Assessment}
\label{sec:propagation}

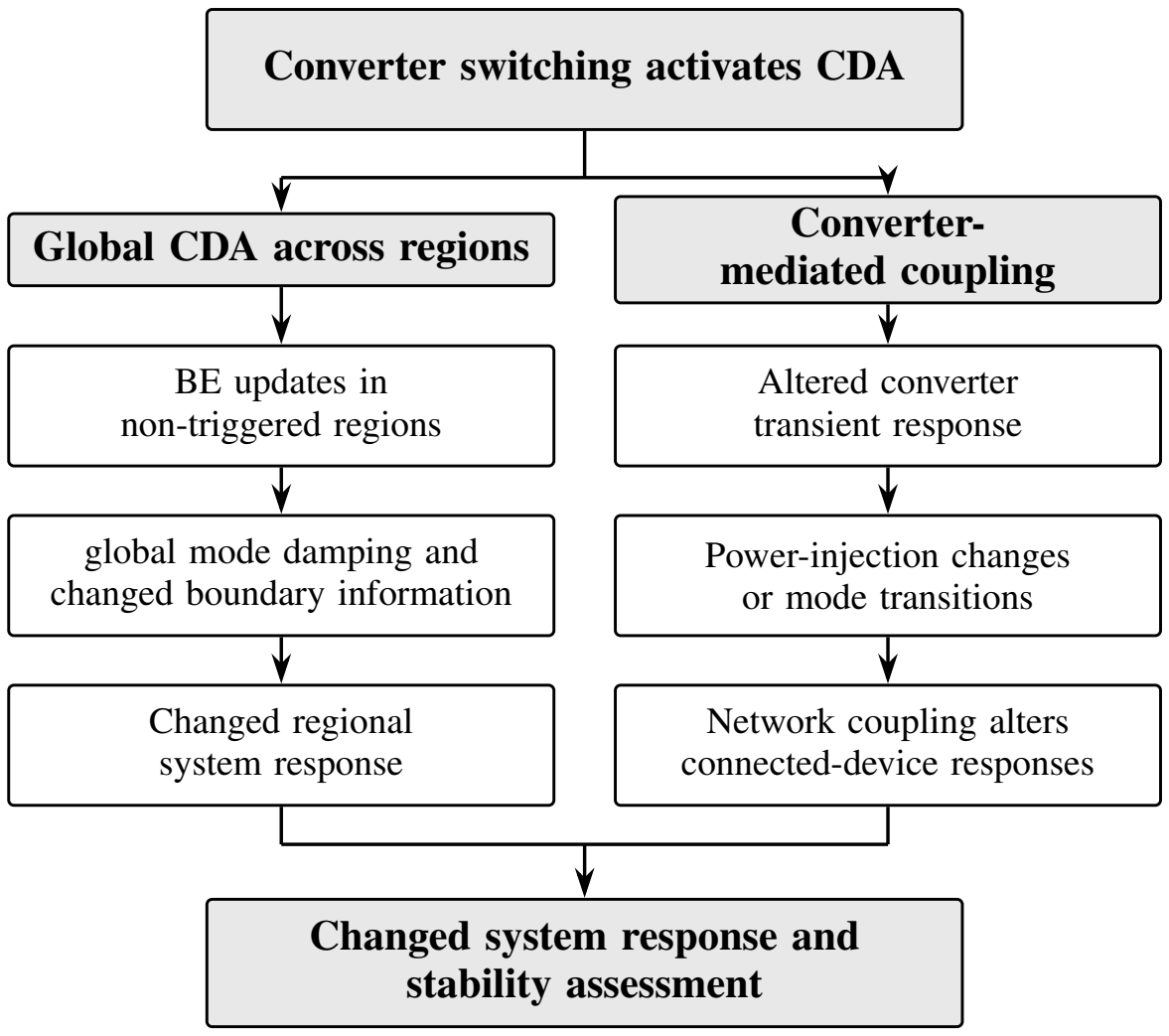
\begin{figure}[htpb]
\centering
\begin{tikzpicture}[
  font=\footnotesize,
  block/.style={draw=black, line width=0.55pt, rounded corners=1pt,
    fill=white, align=center, text width=3.35cm, font=\scriptsize,
    inner xsep=4pt, inner ysep=4pt, minimum height=0.80cm},
  heading/.style={block, fill=black!9, font=\footnotesize\bfseries,
    minimum height=0.48cm, inner ysep=2pt},
  root/.style={block, fill=black!9, text width=4.75cm,
    font=\footnotesize\bfseries},
  line/.style={draw=black, line width=0.65pt},
  arrow/.style={line, -{Stealth[length=2mm,width=1.3mm]}}
]
\node[root] (source) at (0,0) {Converter switching activates CDA};
\node[heading] (direct) at (-2.02,-1.20) {Global CDA across regions};
\node[heading] (indirect) at (2.02,-1.20) {Converter-mediated coupling};
\node[block] (d1) at (-2.02,-2.24)
  {{BE updates in\\non-triggered regions}};
\node[block] (i1) at (2.02,-2.24)
  {Altered converter\\transient response};
\node[block] (d2) at (-2.02,-3.37)
  {{global mode damping and\\changed boundary information}};
\node[block] (i2) at (2.02,-3.37)
  {Power-injection changes\\or mode transitions};
\node[block] (d3) at (-2.02,-4.50)
  {Changed regional\\system response};
\node[block] (i3) at (2.02,-4.50)
  {Network coupling alters\\connected-device responses};
\node[root] (outcome) at (0,-5.95)
  {Changed system response and\\stability assessment};
\draw[line] (source.south) -- (0,-0.72);
\draw[line] (-2.02,-0.72) -- (2.02,-0.72);
\draw[arrow] (-2.02,-0.72) -- (direct.north);
\draw[arrow] (2.02,-0.72) -- (indirect.north);
\draw[arrow] (direct.south) -- (d1.north);
\draw[arrow] (d1.south) -- (d2.north);
\draw[arrow] (d2.south) -- (d3.north);
\draw[arrow] (indirect.south) -- (i1.north);
\draw[arrow] (i1.south) -- (i2.north);
\draw[arrow] (i2.south) -- (i3.north);
\draw[line] (d3.south) -- (-2.02,-5.16);
\draw[line] (i3.south) -- (2.02,-5.16);
\draw[line] (-2.02,-5.16) -- (2.02,-5.16);
\draw[arrow] (0,-5.16) -- (outcome.north);
\end{tikzpicture}
\caption{Two indirect pathways from CDA to system-level stability-assessment changes. Global CDA affects modes in non-triggered regions and modifies boundary-information exchange; converter-mediated coupling changes power injection and connected-device responses.}
\label{fig:cda_paths}
\end{figure}

The preceding section quantifies the mode-wise numerical damping introduced by repeated CDA activations. In practical EMT solvers, a switching event can affect more than the mode local to the switching device. Two indirect system-level pathways might also reverse the stability assessment results, as illustrated in Fig.~\ref{fig:cda_paths}. First, a global CDA policy applies BE updates to all regions, directly changing the damping of modes in non-triggered regions; in partitioned simulations, it also changes the boundary information exchanged between neighboring regions. Second, CDA-induced damping in converter-side electrical modes changes their power injection, which then affects other devices through network power-flow coupling. 

\subsection{Global CDA Across EMT Regions}
\subsubsection{Generator-Mode Damping under Global CDA}
In EMT solvers using a global CDA policy, a switching event in one region can trigger BE updates for all regions \cite{Mahseredjian2014EMTPSimulationOptions}. The event is local, but the numerical treatment is global; modes in regions without switching are therefore also subjected to CDA damping. The damping increase of each affected oscillatory mode can be evaluated using Proposition~\ref{prop:cda_damping_ratio}. In particular, the first-order damping-ratio increase is given by \eqref{eq:slow_damping_ratio} and scales with the modal natural frequency. It can therefore be appreciable for modes at higher frequencies.
\begin{example}
Consider a 100-Hz oscillatory mode with $\zeta=3\%$ and $h=50~\mu$s. Continuous CDA ($\nu_{\rm CDA}=1/h$) increases the damping ratio by approximately $0.785\%$, from $3\%$ to $3.785\%$.
\end{example}

\subsubsection{Combined Integration and Boundary-Exchange Effect}

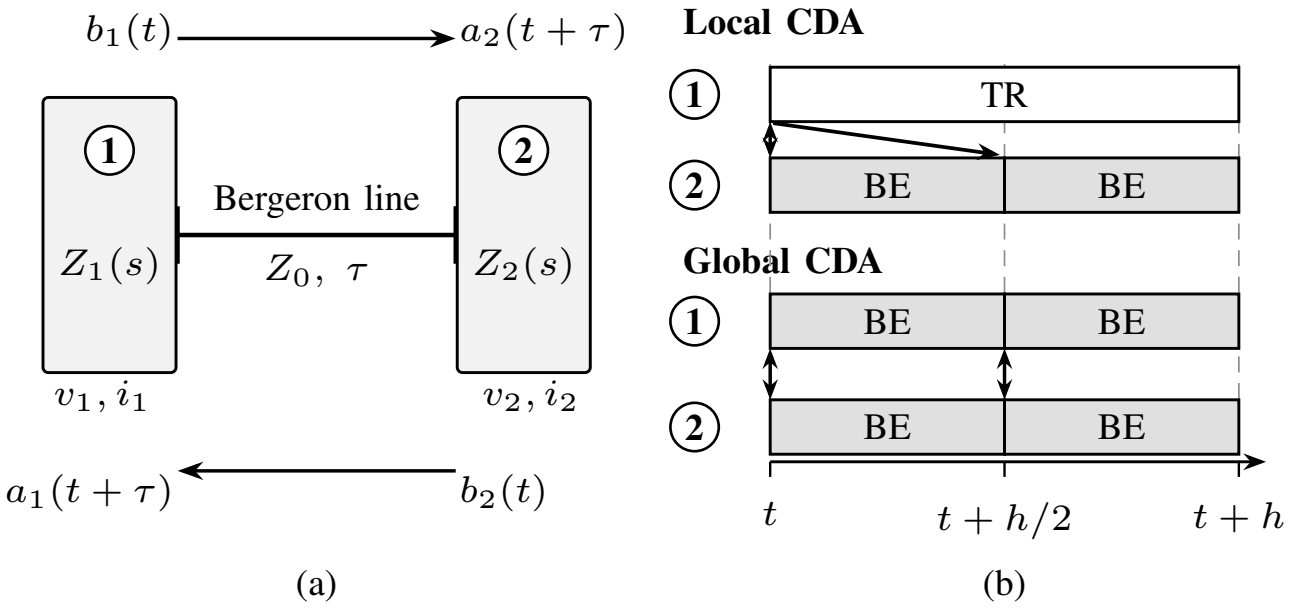
\begin{figure}[htpb]
\centering
\begin{tikzpicture}[
  x=1cm,y=1cm,font=\scriptsize,
  region/.style={draw,rounded corners=1pt,line width=.55pt,fill=black!5,
    minimum width=.88cm,minimum height=1.82cm,align=center},
  rid/.style={draw,circle,line width=.5pt,inner sep=0pt,minimum size=3.2mm,
    font=\scriptsize\bfseries,fill=white},
  wave/.style={-{Stealth[length=1.7mm,width=1.2mm]},line width=.65pt},
  tr/.style={draw,line width=.55pt,fill=white},
  be/.style={draw,line width=.55pt,fill=black!12},
  exchange/.style={{Stealth[length=1.35mm,width=1.0mm]}-{Stealth[length=1.35mm,width=1.0mm]},line width=.65pt},
  infoarr/.style={-{Stealth[length=1.5mm,width=1.1mm]},line width=.7pt},
  guide/.style={densely dashed,black!45,line width=.32pt}
]
\node[region] (r1) at (.68,2.12) {};
\node[region] (r2) at (3.42,2.12) {};
\node[rid] at (.68,2.68) {1};
\node[rid] at (3.42,2.68) {2};
\node at (.68,1.92) {$Z_1(s)$};
\node at (3.42,1.92) {$Z_2(s)$};
\draw[line width=.85pt] (r1.east) -- (r2.west);
\draw[line width=.85pt] (r1.east) ++(0,-.19) -- ++(0,.38);
\draw[line width=.85pt] (r2.west) ++(0,-.19) -- ++(0,.38);
\node[font=\scriptsize,inner sep=1pt,fill=white] at (2.05,2.34) {Bergeron line};
\node[font=\scriptsize,inner sep=1pt,fill=white] at (2.05,1.88) {$Z_0,\ \tau$};
\node[anchor=north east,inner sep=.5pt] at (.98,1.18) {$v_1,i_1$};
\node[anchor=north west,inner sep=.5pt] at (3.12,1.18) {$v_2,i_2$};
\draw[wave] (1.13,3.42) -- (2.97,3.42);
\node[anchor=south east,inner sep=.5pt] at (1.13,3.32) {$b_1(t)$};
\node[anchor=south west,inner sep=.5pt] at (2.97,3.32) {$a_2(t+\tau)$};
\draw[wave] (2.97,.56) -- (1.13,.56);
\node[anchor=north east,inner sep=.5pt] at (1.13,.56) {$a_1(t+\tau)$};
\node[anchor=north west,inner sep=.5pt] at (2.97,.56) {$b_2(t)$};
\node at (2.05,-.20) {(a)};

\begin{scope}[xshift=4.35cm]
  \def\ta{.70}\def\tb{2.25}\def\tc{3.80}
  \def\rowA{3.05}\def\rowB{2.45}
  \def\rowC{1.55}\def\rowD{.85}

  \node[font=\scriptsize\bfseries,anchor=south west]
    at (0,3.32) {Local CDA};
  \node[font=\scriptsize\bfseries,anchor=west]
    at (0,1.95) {Global CDA};

  \foreach \xx in {\ta,\tb,\tc}{
    \draw[guide] (\xx,3.25)--(\xx,.68);
  }

  \node[rid] at (.20,\rowA) {1};
  \node[rid] at (.20,\rowB) {2};

  \draw[tr] (\ta,2.87) rectangle (\tc,3.23);
  \node at (2.25,\rowA) {TR};

  \draw[be] (\ta,2.27) rectangle (\tb,2.63);
  \draw[be] (\tb,2.27) rectangle (\tc,2.63);
  \node at (1.475,\rowB) {BE};
  \node at (3.025,\rowB) {BE};

  \draw[exchange] (\ta,2.87)--(\ta,2.63);
  \draw[infoarr] (\ta+.02,2.86)--(\tb-.03,2.65);

  \node[rid] at (.20,\rowC) {1};
  \node[rid] at (.20,\rowD) {2};

  \foreach \yy in {\rowC,\rowD}{
    \draw[be] (\ta,\yy-.18) rectangle (\tb,\yy+.18);
    \draw[be] (\tb,\yy-.18) rectangle (\tc,\yy+.18);
    \node at (1.475,\yy) {BE};
    \node at (3.025,\yy) {BE};
  }

  \draw[exchange] (\ta,\rowC-.18)--(\ta,\rowD+.18);
  \draw[exchange] (\tb,\rowC-.18)--(\tb,\rowD+.18);

  \draw[-{Stealth[length=1.5mm,width=1.1mm]},line width=.55pt]
    (\ta,.62)--(\tc+.18,.62);

  \foreach \xx in {\ta,\tb,\tc}{
    \draw[line width=.45pt] (\xx,.62)--(\xx,.52);
  }

  \node[anchor=north] at (\ta,.48) {$t$};
  \node[anchor=north] at (\tb,.48) {$t+h/2$};
  \node[anchor=north] at (\tc,.48) {$t+h$};

  \node at (2.25,-.20) {(b)};
\end{scope}
\end{tikzpicture}
\caption{Two-region EMT calculation: (a) two regions connected by a Bergeron line; the arrows indicate the traveling waves and their propagation delay. (b) Local and global CDA calculation schedules. Under local CDA, the regions exchange boundary information at $t$, and region~2 reuses the information received from region~1 at $t$ in its second BE half-step. Under global CDA, updated boundary information is exchanged at both $t$ and $t+h/2$.}
\label{fig:region_cda_schedules}
\end{figure}

In large-scale EMT simulations, commercial solvers usually divide the grid into regions solved by different CPU cores, which exchange electrical quantities at their boundary lines. Consider two connected regions, \regionmark{1} and \regionmark{2}, with a switching event triggering CDA in region~\regionmark{2} at $t$, as illustrated in Fig.~\ref{fig:region_cda_schedules}. Without global CDA, region~\regionmark{2} performs two BE half-steps using the boundary information received from region~\regionmark{1} at $t$, whereas region~\regionmark{1} performs one TR step from $t$ to $t+h$. With global CDA, both regions perform two BE half-steps and exchange updated boundary information at $t$ and $t+h/2$. Global CDA thus changes both the integration method and the boundary information used in the calculation. We quantify their combined effect below.

Consider these two regions connected by a Bergeron line with characteristic impedance $Z_0$ and propagation delay $\tau$. Let $v_i$ and $i_i$ denote the incremental terminal voltage and current of region $i\in$\{\regionmark{1}, \regionmark{2}\}, with current directed into the region. The linearized impedance is $Z_i(s)=v_i(s)/i_i(s)$. Define the incident and reflected traveling waves as
\begin{equation}\label{eq:travel_wave}
a_i=(v_i+Z_0i_i)/2,\qquad b_i=(v_i-Z_0i_i)/2.
\end{equation}
Substituting $v_i=Z_i i_i$ gives the port reflection function
\begin{equation}
\Gamma_i(s)=\frac{b_i(s)}{a_i(s)}
=\frac{Z_i(s)-Z_0}{Z_i(s)+Z_0}
=D_i+\Gamma_{i,\mathrm{dyn}}(s),
\label{eq:region_reflection}
\end{equation}
where $D_i=\lim_{s\rightarrow\infty}\Gamma_i(s)$ is the direct feedthrough gain and the dynamic part $\Gamma_{i,\mathrm{dyn}}$ is strictly proper. The Bergeron line gives $a_1(s)=e^{-s\tau}b_2(s)$ and $a_2(s)=e^{-s\tau}b_1(s)$. Combining these relations with $b_i=\Gamma_i a_i$ yields the closed-loop characteristic equation
\begin{equation}
1-\Gamma_1(s)\Gamma_2(s)e^{-2s\tau}=0.
\label{eq:region_characteristic}
\end{equation}

By comparing the discrete reflection functions with and without global CDA and averaging the leading-order correction over repeated activations, we obtain the combined changes (see Appendix~\ref{app:boundary_exchange})
\begin{equation}
\begin{aligned}
\Delta\Gamma_1(s)
\approx-\frac{\nu_{\rm CDA}h^2}{4}s^2\Gamma_1'(s),\;\Delta\Gamma_2(s)
\approx\frac{\nu_{\rm CDA}h^2}{4}s[\Gamma_2(s)-D_2].
\end{aligned}
\label{eq:region_exchange_average}
\end{equation}
Applying first-order root perturbation to \eqref{eq:region_characteristic} at a simple root $\lambda$ gives the total modal shift due to global CDA, including both the integration-rule change and the modified boundary-information exchange:
\begin{equation}
\Delta\lambda
\approx\frac{\nu_{\rm CDA}h^2}{4}\lambda K(\lambda),
\label{eq:region_eigenvalue_shift}
\end{equation}
where
\begin{equation}
K(s)=
\frac{-s{\Gamma_1'(s)}/{\Gamma_1(s)}
+{(\Gamma_2(s)-D_2)}/{\Gamma_2(s)}}
{2\tau-{\Gamma_1'(s)}/{\Gamma_1(s)}
-{\Gamma_2'(s)}/{\Gamma_2(s)}}.
\label{eq:region_K}
\end{equation}
Unlike the preceding uniform-integration estimate, \eqref{eq:region_eigenvalue_shift} accounts for both the integration-rule change in region~\regionmark{1} and the updated boundary information in both regions~\regionmark{1} and \regionmark{2}.

For lossless passive LC terminations, write $Z_i(\mathrm{j}\omega)=\mathrm{j}X_i(\omega)$, so that $|\Gamma_i(\mathrm{j}\omega)|=1$ and $D_i=\pm1$. Define the port group delay
\begin{equation}
\tau_{g,i}
=-\frac{\mathrm{d}}{\mathrm{d}\omega}
\arg\Gamma_i(\mathrm{j}\omega)
=\frac{2Z_0X_i'(\omega)}{Z_0^2+X_i^2(\omega)}.
\label{eq:region_group_delay}
\end{equation}
Then, the imaginary part of \eqref{eq:region_K} reduces to
\begin{equation}
\Im K(\mathrm{j}\omega)=
\frac{\omega\tau_{g,1}
+\dfrac{2D_2Z_0X_2(\omega)}{Z_0^2+X_2^2(\omega)}}
{2\tau+\tau_{g,1}+\tau_{g,2}}.
\label{eq:region_ImK}
\end{equation}
The Foster expansion gives $X_i'(\omega)\geq0$ and $|X_i(\omega)|\leq\omega X_i'(\omega)$ for $\omega>0$. Consequently,
\begin{equation}
|\Im K(\mathrm{j}\omega)|
\leq\frac{\omega(\tau_{g,1}+\tau_{g,2})}
{2\tau+\tau_{g,1}+\tau_{g,2}}<\omega.
\label{eq:region_ImK_bound}
\end{equation}
For a weakly damped mode, the leading-order damping-ratio change therefore satisfies
\begin{equation}
|\Delta\zeta|\approx
\frac{\nu_{\rm CDA}h^2}{4}\frac{\omega}{\omega_n}
|\Im K(\mathrm{j}\omega)|\lesssim\frac{\nu_{\rm CDA}h^2\omega}{4}.
\label{eq:region_zeta_bound}
\end{equation}
The derivations of \eqref{eq:region_eigenvalue_shift}--\eqref{eq:region_zeta_bound} are given in Appendix~\ref{app:boundary_exchange} of the online version \cite{Peng_Supplementary_2026}. The combined effect therefore retains the same leading-order bound as the uniform-integration estimate, while accounting for the additional change in inter-region information exchange.

\begin{example}
Consider a 100-Hz oscillatory mode with $\zeta=3\%$ and $h=50~\mu$s. Continuous CDA ($\nu_{\rm CDA}=1/h$) gives a combined damping-ratio change of at most approximately $0.785\%$.
\end{example}

\subsection{Converter-Mediated Effects through Power-Flow Coupling}
A second indirect pathway acts through converter-side damping and network power-flow coupling. CDA-induced BE half-steps introduce additional numerical damping into converter-side electrical modes. 

\begin{figure}[htpb]
\centering
\includegraphics[width=0.8\linewidth]{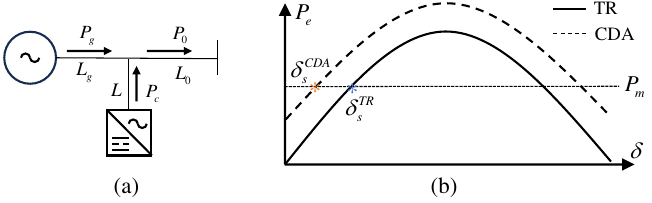}
\caption{(a) Diagram of the converter-generator parallel system. (b) Local $P_e$--$\delta$ shift caused by CDA-mediated reduction in converter injection. At the same rotor angle, the generator electrical power increases by $q=-\alpha\Delta P_c>0$. Before the mechanical torque responds, the resulting decelerating torque moves the rotor toward a smaller angle. The arrow denotes the initial trajectory direction, not the final operating point or a stability boundary.}
\label{fig:converter_power_angle_mechanism}
\end{figure}

For clarity, we consider a parallel generator-converter model as shown in Fig.~\ref{fig:converter_power_angle_mechanism}(a), where the converter is connected to the PCC through an inductance $L$.
For a smooth inductive voltage $v$ with $L\dot i=v$, one TR step and its replacement by two BE half-steps yield
\begin{equation}
\begin{aligned}
 i_{n+1}^{\rm TR}=i_n+\frac{h}{2L}(v_n+v_{n+1}),\;i_{n+1}=i_n+\frac{h}{2L}(v_{n+1/2}+v_{n+1}).
\end{aligned}
\end{equation}
Comparing both equations yields
\begin{equation}
\begin{aligned}
 i_{n+1}-i_{n+1}^{\rm TR}=\frac{h}{2L}(v_{n+1/2}-v_n)=\frac{h^2}{4L}\dot v_n+O(h^3).
\end{aligned}
\end{equation}
Averaging this correction over $\nu_{\rm CDA}$ activations per unit time gives the CDA-induced term in the modified equation
\begin{equation}L\dot i=v+\kappa\dot v,\qquad
\kappa=\frac{\nu_{\rm CDA}h^2}{4},
\label{eq:cda_virtual_inductor}
\end{equation}
where $\nu_{\rm CDA}$ is the average CDA activation frequency and the approximation holds for sufficiently small $h\omega$. At angular frequency $\omega$, the corresponding numerical impedance satisfies
\begin{equation}\label{eq:cda_virtual_resistance}
\begin{aligned}
Z_v(\mathrm{j}\omega)
&=\frac{\mathrm{j}\omega L}{1+\mathrm{j}\omega\kappa}\\
R_v(\omega)
&=\Re\{Z_v(\mathrm{j}\omega)\}
=\frac{\kappa\omega^2L}{1+(\kappa\omega)^2}\approx\frac{\nu_{\rm CDA}h^2\omega^2}{4}L
\end{aligned}
\end{equation}

\begin{example}
Consider a 100-Hz oscillatory mode with $\zeta=3\%$ and $h=50~\mu$s. Continuous CDA ($\nu_{\rm CDA}=1/h$) under ${\rm SCR}=3$ induces a virtual resistance $R_v\approx0.02618$ p.u.
\end{example}

Thus, CDA acts on the converter-side inductive mode as a frequency-dependent virtual series resistance. Its dissipated power is $P_{\rm v}=R_{\rm v}(\omega)I_{\rm rms}^2$. For a converter operating with approximately fixed DC-side input, 
the averaged converter power balance is
\begin{equation}P_{\rm dc}\approx
P_c+P_{\rm v},
\qquad
\Delta P_c\approx-\Delta P_{\rm v}<0.
\label{eq:cda_converter_power_reduction}
\end{equation}
Thus, the additional virtual resistance of CDA reduces the power injection into the PCC.

The reduction in converter injection is transferred to the synchronous generator through the power-flow coupling at the PCC. To expose this mechanism, denote the PCC voltage angle by $\theta$. Let $P_g$ be the generator-side active-power injection and $P_0$ the power delivered to the infinite bus, as shown in Fig.~\ref{fig:converter_power_angle_mechanism}(a). Linearization around a normal operating point gives
\begin{equation}\Delta P_g=b_g(\Delta\delta-\Delta\theta),\,
\Delta P_0=b_0\Delta\theta,\,
\Delta P_g+\Delta P_c=\Delta P_0.
\label{eq:pcc_power_balance}
\end{equation}
Here, $b_g>0$ and $b_0>0$ are the local power-angle slopes of the generator-side and grid-side paths, respectively; for inductive branches, $b_g=(EV_c/X_g)\cos(\delta_0-\theta_0)$ and $b_0=(V_cV_\infty/X_0)\cos\theta_0$. Eliminating $\Delta\theta$ yields
\begin{equation}\begin{aligned}
\Delta P_g=K_s\Delta\delta-\alpha\Delta P_c,\,
K_s=\frac{b_gb_0}{b_g+b_0}>0,\,
\alpha=\frac{b_g}{b_g+b_0}>0.
\end{aligned}
\label{eq:pe_pc_sensitivity}
\end{equation}
For the lossless equivalent, $P_g$ is the generator electrical power $P_e$. Hence, at a fixed rotor angle, a reduction in converter injection gives
\begin{equation}\left.\Delta P_e\right|_\delta
\approx-\alpha\Delta P_c>0.
\label{eq:pe_pc_fixed_angle}
\end{equation}
The resulting local $P$--$\delta$ characteristic therefore shifts upward. Before the mechanical torque responds, the increased electrical torque reduces the power deviations in the swing equation:
\begin{equation}2H\Delta\dot{\omega}
=\Delta P_m-\Delta P_e-D\Delta\omega,
\qquad
\dot{\delta}=\omega_b\Delta\omega.
\label{eq:sg_power_angle_response}
\end{equation}
At the onset of the change, $\Delta P_m$ and $\Delta\omega$ have not yet responded. Then, as $\Delta P_e>0$, the rotor decelerates and its angle starts to move toward a smaller value, which suggests better stability in $P-\delta$ plots as shown in Fig.~\ref{fig:converter_power_angle_mechanism}(b). 

For the actual case study, the full network algebraic equations are used rather than the lossless reduction above. With fixed network parameters, converter reactive-power injection $Q_c$, and frozen generator internal states $\boldsymbol{\xi}$, they define the nonlinear characteristic $P_e=\mathcal{P}(\delta;P_c,Q_c,\boldsymbol{\xi})$, where $P_c>0$ denotes injection from the converter into the PCC. The local sensitivities are $K_s=\partial\mathcal{P}/\partial\delta$ and $\alpha=-\partial\mathcal{P}/\partial P_c$, evaluated at the operating point.

Apart from normal power deviations, nonlinear operating-mode transitions can further magnify this effect. Small numerical changes in converter voltages and currents may shift the onset or recovery of current limiting, blocking, or commutation failure. The resulting mode-dependent changes in power exchange can substantially exceed the initial discretization error. This converter-mediated pathway therefore affects the coupled-system response through both continuous power-flow changes and discrete operating-mode transitions.

\section{Practical Guidelines for an EMT-Based Stability Assessment Workflow for System Operators}
\label{sec:operational_guidelines}

In practical EMT-based stability assessment, CDA cannot generally be treated as a feature that can simply be disabled. It is needed to suppress switching-induced numerical oscillations, while removing it may require substantially smaller time steps and hence a significant increase in computational cost. Moreover, commercial EMT solvers rarely expose their integration and event-handling kernels for such fundamental modifications. 

The following workflow is therefore designed to satisfy the applicability of practical system operators: retain the standard CDA settings whenever the identified modes show no indication of a potential stability-classification reversal, and reserve detailed quantification of CDA-induced damping and targeted time-step refinement for flagged cases. Aligning with practical criteria, we take $3\%$ as the minimum damping-ratio benchmark, and then set the allowable CDA-induced increase to $0.5\%$, i.e., $\Delta\zeta_{\rm th}=0.005$.

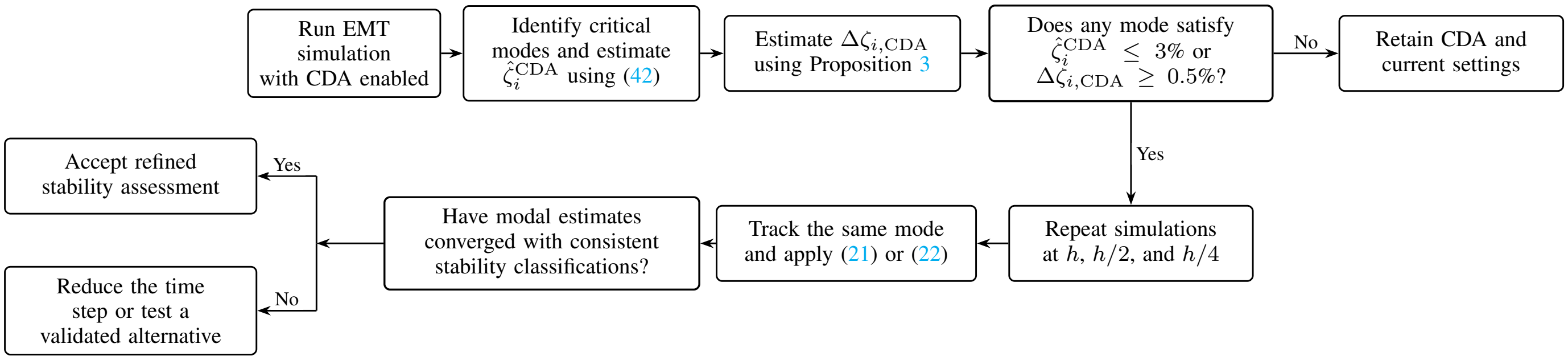
\begin{figure*}[htpb]
\centering
\resizebox{\textwidth}{!}{%
\begin{tikzpicture}[
  font=\footnotesize,
  box/.style={
    draw=black, text=black, line width=0.6pt,
    rounded corners=2pt, fill=white,
    align=center, inner xsep=4pt, inner ysep=4pt,
    minimum height=0.95cm
  },
  decision/.style={
    box, line width=0.7pt
  },
  arrow/.style={
    draw=black, line width=0.6pt,
    -{Stealth[length=1.7mm,width=1.2mm]}
  },
  branch/.style={
    font=\scriptsize, fill=white, inner sep=1.5pt
  }
]

\node[box, text width=2.15cm] (run) at (-0.5,0)
  {Run EMT simulation\\with CDA enabled};

\node[box, text width=2.7cm] (identify) at (2.5,0)
  {Identify critical modes and estimate
   $\hat\zeta_i^{\rm CDA}$ using \eqref{eq:zeta_modal_estimate}};

\node[box, text width=2.7cm] (quantify) at (5.8,0)
  {Estimate $\Delta\zeta_{i,\rm CDA}$ using
   Proposition~\ref{prop:cda_damping_ratio}};

\node[decision, text width=3.3cm] (screen) at (9.45,0)
  {Does any mode satisfy
   $\hat\zeta_i^{\rm CDA}\leq 3$\% or
   $\Delta\zeta_{i,\rm CDA}\geq 0.5$\%?};

\node[box, text width=2.55cm] (retain) at (13.5,0)
  {Retain CDA and current settings};

\draw[arrow] (run.east) -- (identify.west);
\draw[arrow] (identify.east) -- (quantify.west);
\draw[arrow] (quantify.east) -- (screen.west);
\draw[arrow] (screen.east) --
  node[branch, above] {No} (retain.west);

\node[box, text width=2.8cm] (repeat) at (9.45,-2.4)
  {Repeat simulations at
   $h$, $h/2$, and $h/4$};

\node[box, text width=3.0cm] (track) at (5.85,-2.4)
  {Track the same mode and apply
   \eqref{eq:sigma_richardson} or
   \eqref{eq:sigma_unknown_order}};

\node[decision, text width=3.7cm] (check) at (2.0,-2.4)
  {Have modal estimates converged with
   consistent stability classifications?};

\draw[arrow] (screen.south) --
  node[branch, right] {Yes} (repeat.north);

\draw[arrow] (repeat.west) -- (track.east);
\draw[arrow] (track.west) -- (check.east);

\node[box, text width=2.9cm] (accept) at (-3.2,-1.55)
  {Accept refined stability assessment};

\node[box, text width=2.9cm] (retry) at (-3.2,-3.25)
  {Reduce the time step or test a validated alternative};

\coordinate (junction) at (-0.85,-2.4);
\coordinate (yespoint) at (-0.85,-1.55);
\coordinate (nopoint) at (-0.85,-3.25);

\draw[arrow] (check.west) -- (junction);

\draw[black, line width=0.6pt]
  (junction) -- (yespoint);
\draw[arrow] (yespoint) --
  node[branch, above] {Yes} (accept.east);

\draw[black, line width=0.6pt]
  (junction) -- (nopoint);
\draw[arrow] (nopoint) --
  node[branch, above] {No} (retry.east);

\end{tikzpicture}%
}
\caption{Operational workflow for closed-source commercial EMT stability assessment aware of CDA-induced numerical damping.}
\label{fig:cda_operational_workflow}
\end{figure*}

\subsection{Damping-Ratio-Based Risk Screening}

Run the EMT simulation with CDA enabled and identify the critical oscillatory modes from measured signals. For mode $i$, let $\hat\lambda_i=\hat\sigma_i+\mathrm{j}\hat\omega_i$. Its apparent damping ratio is
\begin{equation}
\hat\zeta_i
=-{\hat\sigma_i}/
{\sqrt{(\hat\sigma_i)^2+(\hat\omega_i)^2}}
=-{\Re(\hat\lambda_i)}/
{|\hat\lambda_i|}.
\label{eq:zeta_modal_estimate}
\end{equation}

Estimate the CDA-induced increase $\Delta\zeta_{i,\rm CDA}$. For global CDA, Proposition~\ref{prop:cda_damping_ratio} gives the first-order estimate in \eqref{eq:slow_damping_ratio}; the observed damping ratio can be used as the approximation $\hat\zeta_i$. 
Therefore, we can flag the concerned mode $i$ if
\begin{equation}
\hat\zeta_i\leq 3\%
\quad\text{or}\quad
\Delta\zeta_{i,\rm CDA}\geq\Delta\zeta_{\rm th}=0.5\%.
\label{eq:zeta_risk_threshold}
\end{equation}
The corresponding damping ratio corrected for the estimated CDA contribution is $\hat\zeta_i^{\rm corr}\approx
\hat\zeta_i-\Delta\zeta_{i,\rm CDA}$.
If no critical mode is flagged, retain CDA with the current settings. Otherwise, subject the case to targeted time-step refinement.

\subsection{Targeted Time-Step Refinement and Acceptance}

Repeat a flagged case under the same operating condition and disturbance using time steps $h$, $h/2$, and $h/4$, tracking the same physical mode in all runs. For second-order TR--CDA behavior, use \eqref{eq:sigma_richardson} to estimate the physical modal growth rate; when the effective order is unknown, use \eqref{eq:sigma_unknown_order}. Recalculate the damping ratios using \eqref{eq:zeta_modal_estimate}.

Accept the stability assessment when the modal estimates converge and the extrapolated growth-rate sign and damping-ratio classification relative to 3\% are consistent. Otherwise, further reduce the time step.

\section{Case Studies}
\label{sec:case_studies}
This section verifies the proposed theory.
In the first four examples, we use the open-source EMT solver, VeraGrid \cite{VeraGridSoftware}. Full solver-source access enables inspection of TR/CDA stepping and related analysis.
All code and data will be open-sourced at \url{https://github.com/lingo01/CDA_Induced_Hyperstability} upon acceptance.

In the last example, the proposed method is verified on a large-scale practical transmission grid model with an industrial EMT solver, CloudPSS \cite{Song_CloudPSSHighperformancePower_2020}.

\subsection{RLC Circuit Model}
\begin{figure}[htpb]
\centering
\includegraphics[width=0.85\linewidth]{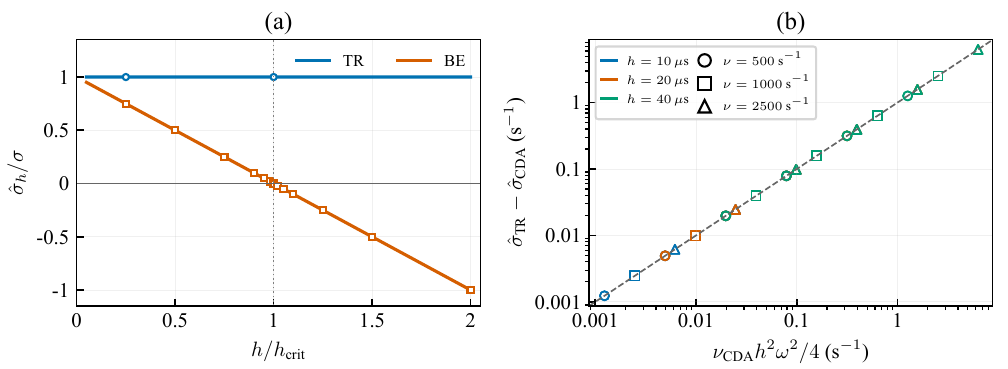}
\caption{RLC validation. (a) Growth rates: analytical curves and solver samples. (b) Measured CDA-induced decay versus the scaling prediction across 72 cases; the dashed line denotes equality.}
\label{fig:rlc_validation}
\end{figure}

A series RLC circuit with $L=10$ mH, $R=-2L\sigma$, and
$C=[L(\sigma^2+\omega^2)]^{-1}$ realizes the unstable poles
$\sigma\pm \mathrm{j}\omega$. For $\sigma=2$ s$^{-1}$ and
$\omega=2\pi\times100$ rad/s, Fig.~\ref{fig:rlc_validation}(a)
shows that BE reverses the growth-rate sign beyond
$h_{\rm crit}=2\sigma/(\sigma^2+\omega^2)=10.13~\mu$s,
whereas TR retains instability. Across 16 combinations of
$\sigma\in\{1,2,5,10\}$ s$^{-1}$ and
$\omega/(2\pi)\in\{50,100,200,400\}$ Hz, the largest relative
threshold error is $6.4\times10^{-10}$. This verifies the elementary
masking mechanism of CDA.

To verify the scaling law \eqref{eq:cda_scaling}, we additionally test 72 combinations of
$\sigma\in\{0,2\}$ s$^{-1}$, modal frequencies $50$--$400$ Hz,
$h\in\{10,20,40\}~\mu$s, and $\nu_{\rm CDA}\in\{500,1000,2500\}$ s$^{-1}$,
using periodic TR/CDA sequences of native solver maps.
Fig.~\ref{fig:rlc_validation}(b) compares the measured damping with
$\nu_{\rm CDA}h^2\omega^2/4$: the maximum discrepancy is $0.126\%$.
The fitted exponents for activation frequency, time step, and modal frequency
are $1.0000$, $1.9997$, and $1.9997$, respectively.

\subsection{Detailed Three-Phase Converter Model}
\begin{figure}[htpb]
\centering
\includegraphics[width=0.85\linewidth]{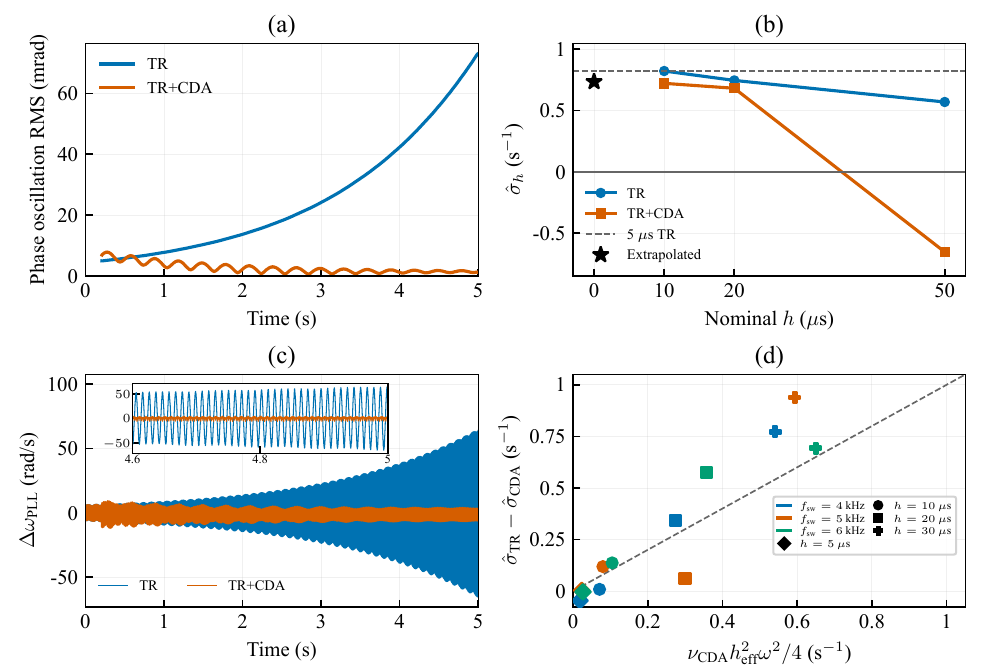}
\caption{Converter validation. (a) PLL phase-oscillation RMS. (b) Growth rates under step refinement; the star denotes extrapolation. (c) PLL angular-frequency error over 0--5 s with a 4.6--5 s inset; blue: TR, orange: TR+CDA. (d) Measured added decay versus actual-step scaling prediction across nine settings; the dashed line denotes equality.}
\label{fig:converter_validation}
\end{figure}

We use the default 30-MW converter model in VeraGrid with 5-kHz PWM and PLL gains $K_p=50$ and $K_i=250000$. CDA applies two BE steps after the diode topology switching events. 
At a nominal time step of $h=50~\mu$s, the PLL modal growth rate fitted over 0.30--0.49 s changes from $+0.570$ to
$-0.653$ s$^{-1}$. Figs.~\ref{fig:converter_validation}(a) and (c) extend the simulation
to 5 s, showing the PLL phase-oscillation RMS and angular-frequency
error relative to the 50-Hz grid: oscillations grow under TR but are suppressed by CDA. 
It is clear that both methods generate opposite stability conclusions.
In Fig.~\ref{fig:converter_validation}(b), the TR gives $+0.824$ and $+0.823$ s$^{-1}$ at
$5$ and $10~\mu$s, which confirms physical instability.

Refining CDA to $20$ and $10~\mu$s restores positive growth in 
Fig.~\ref{fig:converter_validation}(b). 
Besides, the proposed approximation method \eqref{eq:sigma_richardson}
gives the extrapolation $\sigma\approx+0.736$ s$^{-1}$, which reflects the correct sign with approximately $11\%$ error relative to the fine reference. 
Event-dependent steps prevent an exact nominal-$h^2$ interpretation here. 
Thus, the numerical example indicates that a decaying EMT waveform alone is insufficient evidence of stability because of the intermittent CDA, and the numerical damping can be approximated by using the test data even for closed-source EMT solvers.

We further compare $f_{\rm sw}\in\{4,5,6\}$ kHz and
$h\in\{10,20,50\}~\mu$s, fitting each TR/CDA perturbation pair over
0.21--0.29 s. Since switching events shorten steps,
Fig.~\ref{fig:converter_validation}(d) uses
$h_{\rm eff}^2=2\sum_e(\delta_{e,1}^2+\delta_{e,2}^2)/N_e$,
where $\delta_{e,1},\delta_{e,2}$ are the actual BE steps and
$N_e$ is the CDA activation count in the fitting window.
By \eqref{eq:kappa_evt}, this gives
$\kappa_{\rm evt}=\nu_{\rm CDA}h_{\rm eff}^2/4$.

\subsection{Small-Signal Test of Transmission Grid Model with Both Converter and Synchronous Generator}
\label{subsec:gfl_generator}

A 40-MW synchronous generator is connected in parallel with the 30-MW converter of the preceding case.
The topology is the same as that in Fig.~\ref{fig:converter_power_angle_mechanism}.
The converter uses 5-kHz PWM and PLL gains $K_p=26.75$ and $K_i=90000$. Starting from a common state at $t=0.3$ s, we compare TR and TR+CDA at $h=50~\mu$s with a $5~\mu$s TR reference.

\begin{figure}[htpb]
\centering
\includegraphics[width=0.9\linewidth]{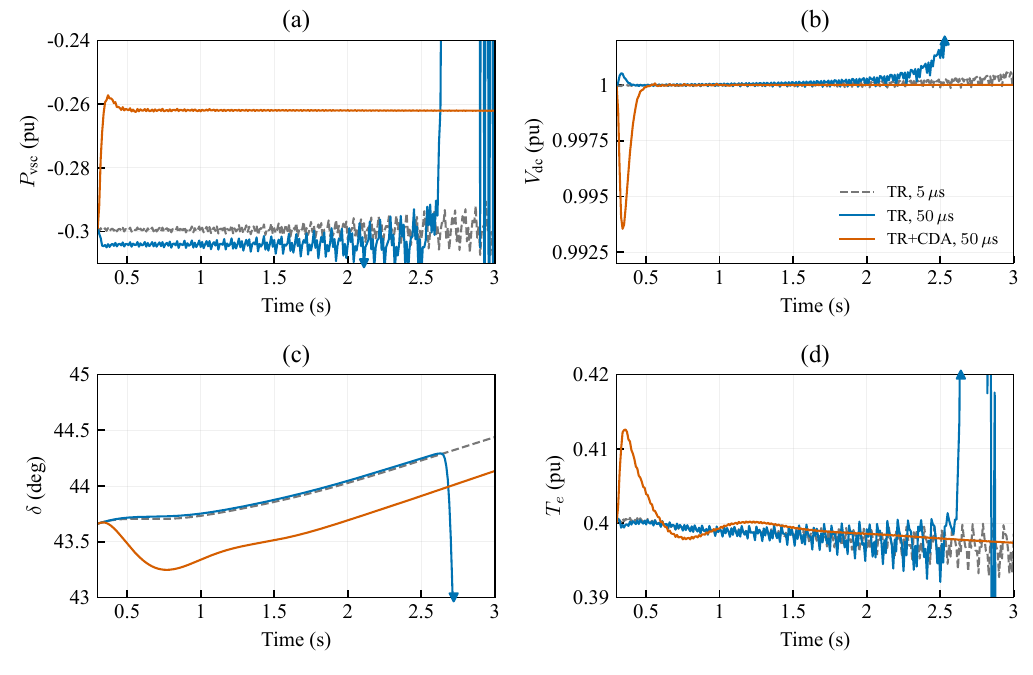}
\caption{Response to one PLL phase small-signal perturbation at $0.3$ s under TR and TR+CDA, with a $5~\mu$s TR reference. Curves show centered 20-ms moving averages.}
\label{fig:hybrid_perturbation}
\end{figure}

In the small-signal tests, a single $+0.005$-rad perturbation is applied to the PLL phase at $t=0.3$ s. Then, both TR runs retain growing oscillations, whereas CDA suppresses their growth, as shown in Fig.~\ref{fig:hybrid_perturbation}. The difference extends beyond the converter, and the altered power exchange changes the generator torque $T_e$ and rotor-angle trajectory $\delta$. Thus, numerical damping in the converter can also affect the slower generator response. The large excursion of the $50~\mu$s TR trajectory after approximately 2.6 s occurs after converter limiting begins.

We assess the 60-Hz PLL mode using the workflow in Fig.~\ref{fig:cda_operational_workflow} of Section~\ref{sec:operational_guidelines}. At $50~\mu$s, TR+CDA gives an apparent damping ratio of $0.281\%$, below the $3\%$ threshold. Subtracting this increase gives a first-order corrected damping ratio of $+0.142\%$. The damping-ratio criterion triggers step refinement. From the modal envelope, the PLL perturbation response gives growth rates of $-1.059$, $+0.029$, and $+0.391~\mathrm{s}^{-1}$ at $50$, $25$, and $12.5~\mu$s, respectively. The three-step extrapolation in \eqref{eq:sigma_unknown_order} gives $+0.571~\mathrm{s}^{-1}$ with the equivalent order $p=1.5882$.
As mentioned in Section~\ref{sec:operational_guidelines}, the extrapolation does not require knowledge of the internal solution information of the simulator, making it applicable to practical black-box commercial solvers used by system operators.
At 60~Hz, the extrapolated growth rate corresponds to a damping ratio of $-0.1515\%$ by \eqref{eq:zeta_modal_estimate}. The $2.5~\mu$s TR reference gives $+0.576~\mathrm{s}^{-1}$, or $-0.1528\%$ damping. The refined assessment thus recovers the PLL instability masked by CDA at $50~\mu$s.

\subsection{Large-Signal Tests of Transmission Grid Model with Both Converter and Synchronous Generator}

\subsubsection{Nonlinear Power-Angle Characteristic}

The nonlinear $P_e$--$\delta$ characteristics are calculated from the actual network algebraic equations, with the generator internal states, converter reactive-power injection, and infinite-bus voltage fixed at their TR $5~\mu$s reference values; only the measured converter active-power injection is varied. The network equations and parameters are summarized in Appendix~\ref{app:network_pd}.

\begin{figure}[htpb]
\centering
\includegraphics[width=0.85\linewidth]{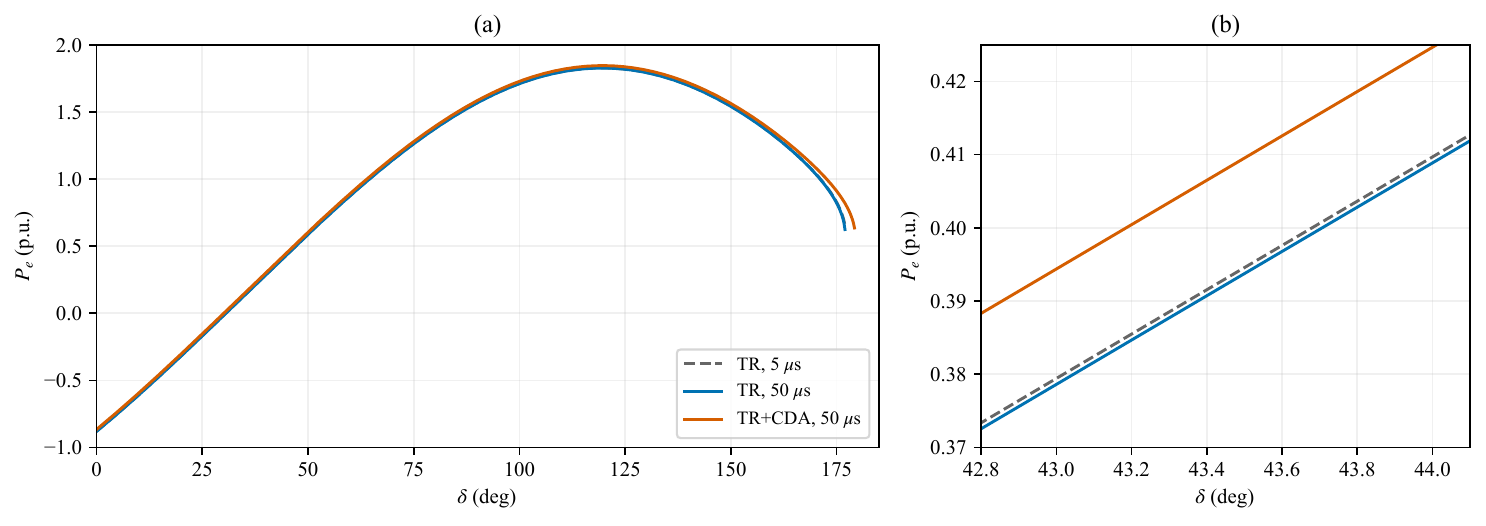}
\caption{Nonlinear $P_e$--$\delta$ characteristics calculated from the actual network equations under TR $5~\mu$s, TR $50~\mu$s, and TR+CDA $50~\mu$s. The generator internal states, converter reactive-power injection, and infinite-bus voltage are fixed to the TR $5~\mu$s reference; only converter active-power injection is varied.}
\label{fig:hybrid_power_angle}
\end{figure}

In the main window ($0.35$--$0.45$ s), the converter injection decreases from $29.106$ MW under TR to $25.511$ MW under TR+CDA. Fig.~\ref{fig:hybrid_power_angle} shows that this reduction shifts the nonlinear characteristic upward in the operating region. Around $\delta=44^\circ$, the upward shift is approximately $1.58$ MW. This agrees with the local estimate $\Delta P_{e\mid \delta}=-\alpha\Delta P_c$, using $\alpha\approx0.439$ and $\Delta P_c=-3.595$ MW. In the second window ($0.60$--$0.80$ s), the converter injection also decreases, from $29.087$ to $25.755$ MW, and the characteristic exhibits the same upward shift.

\begin{table}[htpb]
\centering
\caption{Converter injection and rotor-angle response in the SG--GFL case.}
\label{tab:hybrid_power_angle_results}
\small
\resizebox{\columnwidth}{!}{%
\begin{tabular}{cccc}
\hline
Window (s) &
$P_c$ (MW), TR/CDA &
$\Delta P_c$ (MW) &
$\delta_{\rm CDA}$ (deg), start/end\\
\hline
0.35--0.45 & 29.106/25.511 & $-3.595$ & 43.6608/43.5648\\
0.60--0.80 & 29.087/25.755 & $-3.332$ & 43.3198/43.2494\\
\hline
\end{tabular}%
}
\end{table}
The EMT rotor-angle trajectory moves toward smaller angles in both windows, consistent with the initial deceleration predicted by \eqref{eq:sg_power_angle_response}. 

\subsubsection{Three-Phase Fault Test}

\begin{figure}[hptb]
\centering
\includegraphics[width=0.85\columnwidth]{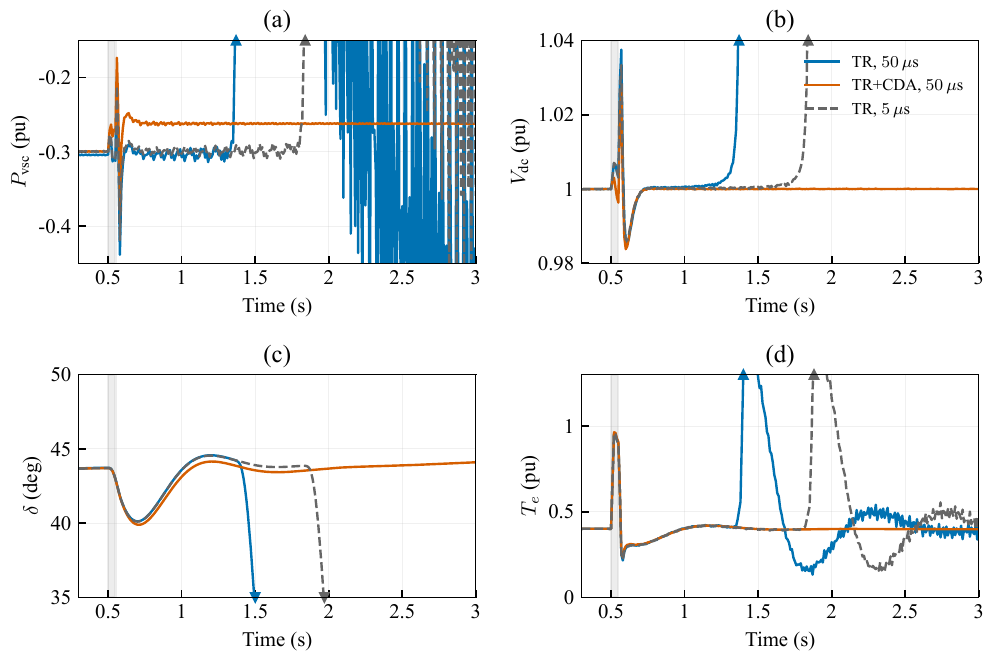}
\caption{SG--GFL response to a three-phase converter-terminal fault at $t=0.5$--$0.55$ s. Curves show centered 20-ms moving averages; the shaded interval denotes the fault.}
\label{fig:hybrid_fault}
\end{figure}

A short-circuit fault is applied at the converter terminal from $t=0.5$ to $0.55$ s. As shown in Fig.~\ref{fig:hybrid_fault}, the $5$ and $50~\mu$s TR responses exhibit growing oscillations and lose PLL synchronism after fault clearing, whereas TR+CDA restores the DC voltage and maintains bounded power exchange. The resulting difference in converter power transfer also changes the generator torque and rotor-angle trajectory, demonstrating that the integration rule can alter the apparent post-fault response of the coupled grid.

\subsection{Verification in a Practical Transmission Grid}
\label{sec:regional_grid_case}

\begin{figure}[htpb]
\centering
{\includegraphics[width=0.6\columnwidth]{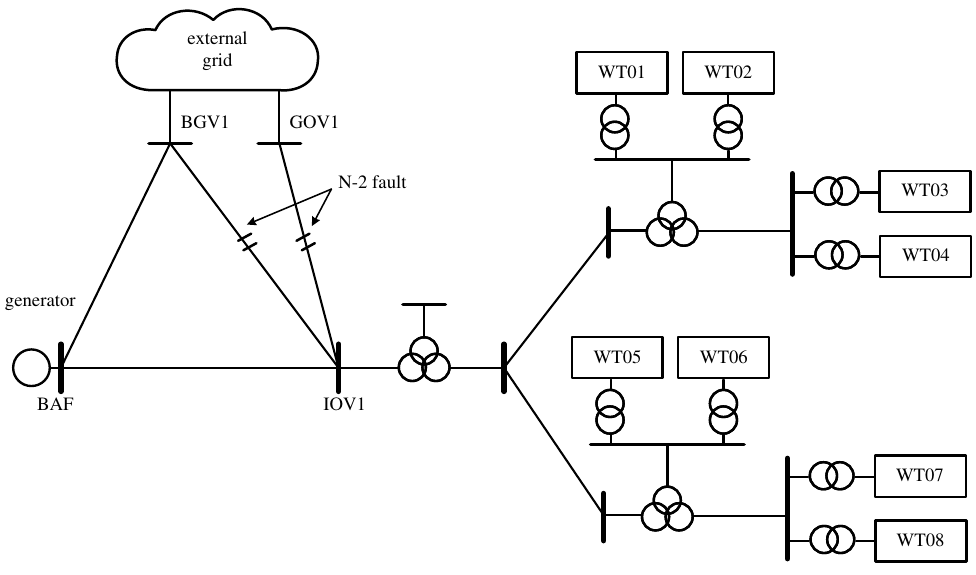}}
\caption{Diagram of the concerned region in a practical transmission grid.}
\label{fig:grid_diagram}
\end{figure}

\begin{figure}[htpb]
\centering
\includegraphics[width=0.8\columnwidth]{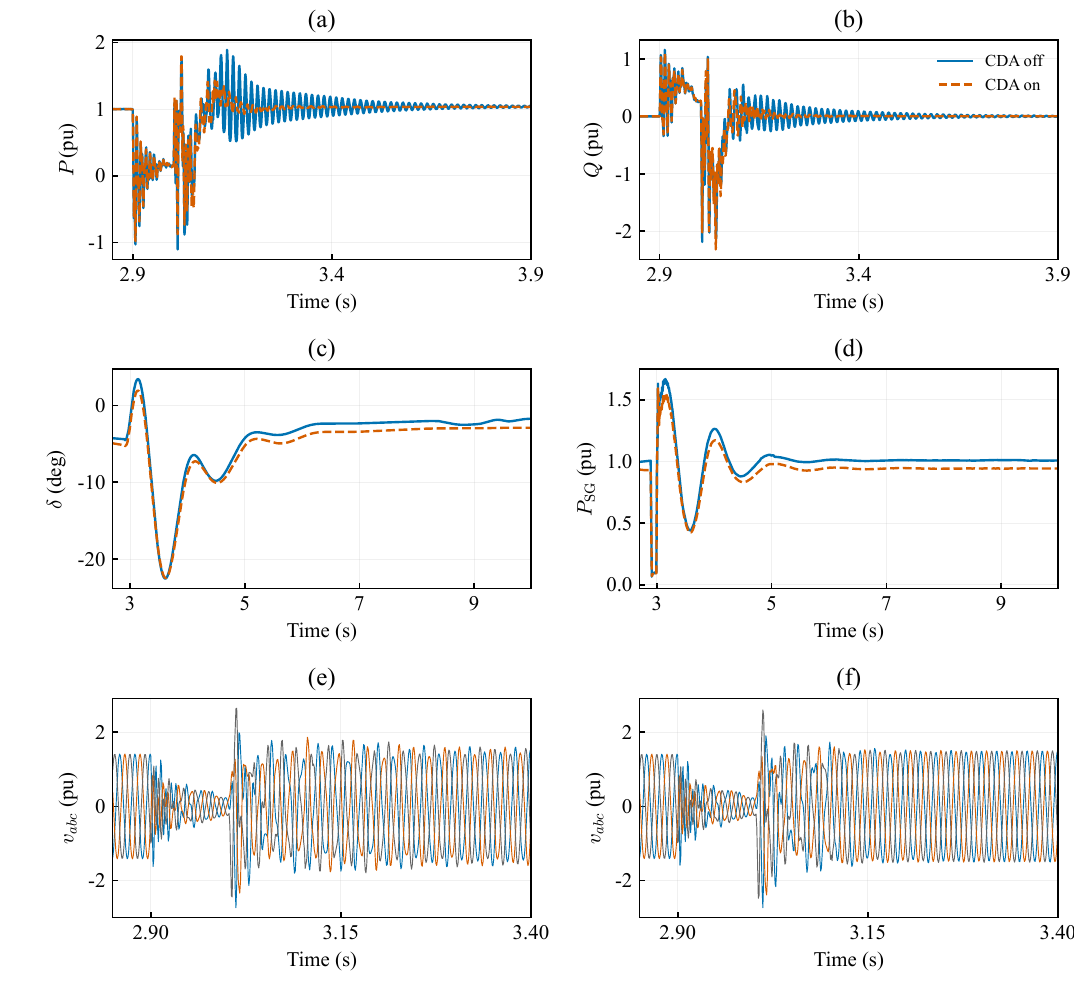}
\caption{Waveforms at $h_{\max}=60~\mu$s. The fault occurs at $t=2.9$~s and is cleared at $3.0$~s. WF01--WF06 are disconnected at $3.1$~s. (a), (b) Instantaneous active and reactive power at WF08, respectively. (c), (d) Rotor angle and cycle-averaged terminal active power of the generator at BAF. (e), (f) WF08 phase voltages with CDA disabled and enabled, respectively. 
}
\label{fig:regional_grid_rms}
\end{figure}

We then verify the proposed method on a practical regional transmission grid model. The full EMT model contains more than 16,000 buses, with peak renewable-energy penetration exceeding 50\% and HVDC transmission capacity exceeding 40~GW. 
The case arose from the design of a practical cutoff strategy to damp electromagnetic oscillations following an $N-2$ short-circuit contingency in the area shown in Fig.~\ref{fig:grid_diagram}, where wind farms and synchronous generators share the same power export corridor.
The strategy is designed to cut off WF01--WF06, and the task is to verify whether the remaining system satisfies the damping-ratio restriction.
Fig.~\ref{fig:regional_grid_rms} presents the transient responses with global CDA disabled and enabled.

\begin{figure}[htpb]
\centering
{\includegraphics[width=0.85\linewidth]{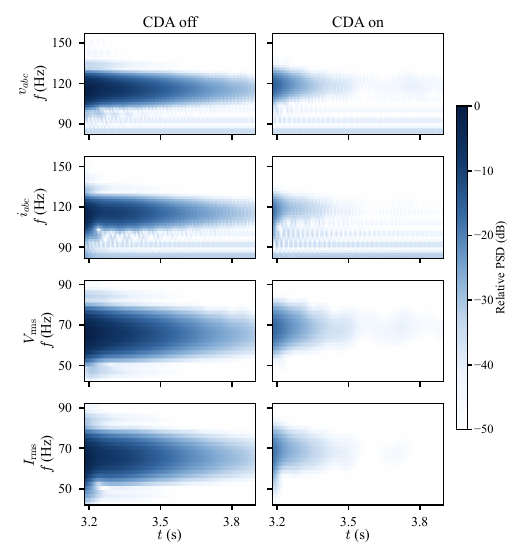}}
\caption{Power spectral density at $h_{\max}=60~\mu$s with CDA on/off, derived by short-time Fourier transform. The upper two rows show the mean power spectral density of the three phases. The lower two show the one-cycle RMS signals. Each row shares a reference across CDA settings (128-ms Hann window, 5-ms shift).}
\label{fig:regional_grid_cda}
\end{figure}

In Fig.~\ref{fig:regional_grid_cda}, we show the post-trip response at the terminal of the wind turbine WF08. At a maximum step of $60~\mu$s, global CDA attenuates the $116$--$119$~Hz component in the phase voltages and currents and the corresponding $66$--$69$~Hz component in their one-cycle RMS values.
The short-time Fourier transform plots clearly show that CDA increases the damping of all measured quantities. At nearby receiving-end HVDC stations, including LCC and MMC installations, global CDA also yields higher fitted voltage damping ratios at seven of the eight measurement points in Table~\ref{tab:hvdc_receiving_damping}.
In HVDC-integrated regions, CDA is frequently activated as HVDCs are typically modeled using detailed switching models to simulate commutation failure. Consequently, the damping of HVDC regions with/without global CDA stems primarily from inter-area information exchange and fluctuations in power flow.
 
\begin{table}[htpb]
\centering
\caption{Apparent voltage damping ratios at HVDC receiving ends}
\label{tab:hvdc_receiving_damping}
\begin{tabular}{@{}lclc@{}}
\toprule
Point & CDA off $\to$ on (\%) & Point & CDA off $\to$ on (\%) \\
\midrule
QB11 & $-0.39\to-0.14$ & BC21 & $-0.14\to+0.28$ \\
QB12 & $-0.39\to-0.41$ & BC22 & $-0.15\to+0.29$ \\
QB21 & $+0.29\to+1.76$ & GI & $-0.59\to+1.87$ \\
QB22 & $-1.09\to+1.45$ & HF & $-0.42\to+0.10$ \\
\bottomrule
\end{tabular}
\end{table}

Table~\ref{tab:regional_grid_damping} compares the damping ratios estimated from the simulated waveforms using Prony analysis. 
At $60~\mu$s, enabling global CDA moves the estimated damping ratio above the $3\%$ threshold. 
However, the first-order increase in damping ratio predicted by \eqref{eq:slow_damping_ratio} is $\Delta \zeta=1.119\%>\Delta \zeta_{\rm th}=0.5\%$.
Accordingly, detailed analysis of the CDA impact is required under the workflow in Fig.~\ref{fig:cda_operational_workflow}.
In contrast, the damping ratio in the small-step simulation ($6~\mu$s) is $1.54\%<3\%$.
In practice, a damping ratio below 3\% is considered to require specific control actions, either preventive or emergency. Consequently, this case shows that CDA can lead to a misleading stability assessment and an incorrect decision on whether control actions are required.

\begin{table}[htpb]
\caption{Damping ratios from one-cycle RMS signals}
\label{tab:regional_grid_damping}
\centering
\setlength{\tabcolsep}{3.5pt}
\begin{tabular}{@{}ccccc@{}}
\toprule
CDA on & CDA on & Second-order & CDA on & CDA off \\
$60~\mu$s & $30~\mu$s & extrapolation & $6~\mu$s & $6~\mu$s \\
\midrule
3.81 & 2.61 & 1.35 & 1.54 & NaN \\
\bottomrule
\end{tabular}
\end{table}

Following the workflow of Fig.~\ref{fig:cda_operational_workflow}, we extrapolate the growth rates using \eqref{eq:sigma_richardson} and convert them to damping ratios. The extrapolation achieves similar precision to the independent $6~\mu$s baseline as shown in Table~\ref{tab:regional_grid_damping}, and both estimates are below $3\%$.
In other words, using only two large-step simulations ($60~\mu$s and $30~\mu$s), we achieve accuracy comparable to that of the small-step simulation ($6~\mu$s).
The simulation with global CDA disabled at $6~\mu$s does not converge, which shows the importance of enabling this setting in practical large-scale EMT simulations and also the necessity to use the proposed estimation method.

\section{Conclusion}
\label{sec:conclusion}

This paper reveals that repeated CDA activations can reverse the stability classification of weakly unstable oscillatory modes in EMT simulations. We derive the approximate CDA-induced artificial damping $d_{\rm CDA}\approx\nu_{\rm CDA}h^2\omega^2/4$, yielding the approximate hyperstability boundary $0<\sigma\lesssim\nu_{\rm CDA}h^2\omega^2/4$. The reversal risk increases with CDA activation frequency, the square of the time step, and the square of modal frequency. We further identify two pathways through which the artificial damping propagates to system-level stability assessment results: global CDA across EMT regions, which modifies algorithmic boundary-information exchange, and converter-mediated power redistribution, which reshapes power flows.

For practical applications with closed-source EMT solvers, we further develop an operator-oriented assessment workflow combining damping-ratio-based risk screening, targeted time-step refinement, and modal-growth-rate extrapolation. The workflow reserves additional simulations for cases flagged by the screening stage and determines the physical modal stability without requiring access to or modification of the solver's internal CDA implementation.

\bibliographystyle{IEEEtran}
\bibliography{references_CDA}

\appendices

\section{{Proofs of the Propositions}}
\label{app:proofs}

\subsection{Proof of Proposition~\ref{prop:theta_scheme_stability_damping}}
\begin{proof}
{Direct calculation gives}
\begin{equation}
{
|R_\theta(h\lambda)|^2-1
=
\frac{2h\sigma+(1-2\theta)h^2(\sigma^2+\omega^2)}
{(1-\theta h\sigma)^2+(\theta h\omega)^2}.
}
\end{equation}
{The denominator is positive whenever the numerical update is well-defined, so $|R_\theta|<1$ is equivalent to \eqref{eq:theta_stability}. For $\lambda=\mathrm{j}\omega$,}
\begin{equation}
{
|R_\theta(\mathrm{j}h\omega)|^2
=\frac{1+(1-\theta)^2h^2\omega^2}
{1+\theta^2h^2\omega^2}.
}
\end{equation}
{Substitution into $d_\theta=-h^{-1}\ln|R_\theta|$ gives the exact expression in \eqref{eq:theta_damping}; Taylor expansion of the logarithm gives its stated approximation.}
\end{proof}

\subsection{Proof of Proposition~\ref{prop:event_cda_damping}}
\begin{proof}
{For activation $e$, the ratio between the amplification under the two BE substeps and that under the TR step over the same interval is}
\begin{equation}
{
\rho_e(\lambda)
=\frac{R_{\rm BE}(\delta_{e,1}\lambda)
R_{\rm BE}(\delta_{e,2}\lambda)}
{R_{\rm TR}(h\lambda)}.
}
\end{equation}
{All non-event TR updates are common to the two trajectories and cancel in their ratio. Since the scalar modal amplification factors commute, the total ratio is $\prod_e\rho_e(\lambda)$. Taking its logarithm and dividing by $T$ gives \eqref{eq:cda_event_shift}.}

For $\lambda=\mathrm{j}\omega$, $|R_{\rm TR}(\mathrm{j}\omega h)|=1$ and
$|R_{\rm BE}(\mathrm{j}\omega\delta_{e,k})|=(1+\omega^2\delta_{e,k}^2)^{-1/2}$, so
\begin{equation}
{
d_{\rm CDA}^{\rm evt}(\omega)
=\frac{1}{2T}\sum_{e=1}^{N_e}
\left[
\ln(1+\omega^2\delta_{e,1}^2)
+\ln(1+\omega^2\delta_{e,2}^2)
\right].
}
\end{equation}

{Finally, using $h=\delta_{e,1}+\delta_{e,2}$, we obtain the following expansion of the logarithm of the event ratio}
\begin{equation}
{
\begin{aligned}
\operatorname{Log}\rho_e(\lambda)
={}&-\operatorname{Log}(1-\delta_{e,1}\lambda)
-\operatorname{Log}(1-\delta_{e,2}\lambda)\\
&+\operatorname{Log}(1-h\lambda/2)
-\operatorname{Log}(1+h\lambda/2)\\
={}&\frac{\lambda^2}{2}
(\delta_{e,1}^2+\delta_{e,2}^2)
+O(|\lambda|^3h^3).
\end{aligned}
}
\end{equation}
{Summing over events and dividing by $T$ gives the first expansion in \eqref{eq:cda_event_scaling}. Expanding the exact oscillatory expression above gives the second expansion, with the coefficient $\kappa_{\rm evt}$ defined in \eqref{eq:kappa_evt}.}
\end{proof}

\subsection{Proof of Proposition~\ref{prop:cda_damping_ratio}}
\begin{proof}
{For uniform activations, Proposition~\ref{prop:event_cda_damping} gives}
\begin{equation}
{
\begin{aligned}
\Delta\lambda_{\rm eff}
&=\nu_{\rm CDA}\operatorname{Log}
\frac{R_{\rm CDA}(h\lambda)}{R_{\rm TR}(h\lambda)}\\
&=-\nu_{\rm CDA}\operatorname{Log}
\left(1-\frac{h^2\lambda^2}{4}\right)\\
&=\frac{\nu_{\rm CDA}h^2}{4}\lambda^2
+O(\nu_{\rm CDA}h^4|\lambda|^4).
\end{aligned}
}
\end{equation}
{Writing $\kappa=\nu_{\rm CDA}h^2/4$ and differentiating $\zeta=-\Re(\lambda)/|\lambda|$ yields}
\begin{equation}
{
\Delta\zeta_{\rm CDA}
=-\frac{\Re(\Delta\lambda_{\rm eff})}{\omega_n}
-\frac{\zeta}{\omega_n^2}
\Re(\bar{\lambda}\Delta\lambda_{\rm eff}).
}
\end{equation}
{Since $\Re(\lambda^2)=\omega_n^2(2\zeta^2-1)$ and
$\Re(\bar{\lambda}\lambda^2)=-\zeta\omega_n^3$, substitution gives}
\begin{equation}
{
\Delta\zeta_{\rm CDA}
=\kappa\omega_n(1-\zeta^2)
=\frac{\nu_{\rm CDA}h^2\omega_n}{4}(1-\zeta^2),
}
\end{equation}
{which is \eqref{eq:slow_damping_ratio} to first order.}
\end{proof}

\subsection{Proof of Proposition~\ref{prop:cda_hyperstability}}
\begin{proof}
{For uniform activations, Proposition~\ref{prop:event_cda_damping} gives
$\Delta\lambda_{\rm CDA}^{\rm evt}
=\nu_{\rm CDA}\operatorname{Log}[R_{\rm CDA}(h\lambda)/R_{\rm TR}(h\lambda)]$.
For $\lambda=\sigma+\mathrm{j}\omega$, define}
\begin{equation}
{
A_\pm=(1\pm h\sigma/2)^2+(h\omega/2)^2.
}
\end{equation}
{The TR and CDA amplification magnitudes are}
\begin{equation}
{
|R_{\rm TR}(h\lambda)|=\left(\frac{A_+}{A_-}\right)^{1/2},
\qquad
|R_{\rm CDA}(h\lambda)|=\frac{1}{A_-}.
}
\end{equation}
Taking the real part of the event-level correction gives
$\Re\{\Delta\lambda_{\rm CDA}^{\rm evt}\}
=\nu_{\rm CDA}(\ln|R_{\rm CDA}|-\ln|R_{\rm TR}|)$.
Substitution into 
\begin{equation}
\hat\sigma_{\rm eff}
=\frac{\ln|R_{\rm TR}(h\lambda)|}{h}
+\Re\Delta\lambda_{\rm CDA}^{\rm evt},
\end{equation}
then gives
\begin{equation}
{
2h\hat\sigma_{\rm eff}
=(1-\nu_{\rm CDA}h)\ln A_+
-(1+\nu_{\rm CDA}h)\ln A_-.
}
\label{eq:sigma_eff_expanded}
\end{equation}
{Thus, $\hat\sigma_{\rm eff}<0$ is equivalent to
$A_+^{1-\nu_{\rm CDA}h}<A_-^{1+\nu_{\rm CDA}h}$, which is
\eqref{eq:false_region_exact}.}

{For $0<\sigma\ll|\omega|$, let
$L=\ln[1+(h\omega/2)^2]$. A first-order expansion gives}
\begin{equation}
{
\ln A_\pm
=L\pm\frac{h\sigma}{1+(h\omega/2)^2}+O(\sigma^2).
}
\label{eq:log_expansion_sigma}
\end{equation}
{Substitution into \eqref{eq:sigma_eff_expanded} yields}
\begin{equation}
{
\hat\sigma_{\rm eff}
=\frac{\sigma}{1+(h\omega/2)^2}
-\nu_{\rm CDA}\ln\!\left[1+\left(\frac{h\omega}{2}\right)^2\right]
+O(\sigma^2).
}
\end{equation}
{The condition $\hat\sigma_{\rm eff}<0$ gives
\eqref{eq:false_region_firstorder}. Finally, for $|h\omega|\ll1$,}
\begin{equation}
{
\left[1+\left(\frac{h\omega}{2}\right)^2\right]
\ln\!\left[1+\left(\frac{h\omega}{2}\right)^2\right]
=\frac{h^2\omega^2}{4}+O(h^4\omega^4),
}
\end{equation}
{which gives \eqref{eq:false_region_scaling}.}
\end{proof}

\section{Derivation of Combined Effect of Global CDA}
\label{app:boundary_exchange}

We first compare the two calculation modes with CDA activated at every time step. Consider a finite-dimensional linearization of the $i$-th region in the traveling-wave coordinates:
\begin{equation}
\dot{x}_i=A_ix_i+B_ia_i,\qquad b_i=C_ix_i+D_ia_i,
\label{eq:app_port_state}
\end{equation}
where $a$ is the incident traveling wave defined in \eqref{eq:travel_wave}.
Its dynamic reflection function is $\Gamma_{i,\mathrm{dyn}}(s)=C_i(sI-A_i)^{-1}B_i$. To obtain the corresponding numerical reflection functions, substitute a sampled exponential response $x_i(t)=\hat{x}_ie^{st}$, $a_i(t)=\hat{a}_ie^{st}$ and $b_i(t)=\hat{b}_ie^{st}$ into the difference equations of each integration scheme. The ratio $\hat{b}_i/\hat{a}_i$ then describes the port response produced by that scheme. For brevity, the region subscript is omitted where the calculation applies to either region.

1) BE with boundary information updated at each half-step: the BE update over $[t,t+h/2]$, with the boundary input available at $t$, is
\begin{equation}
\frac{x(t+h/2)-x(t)}{h/2}=Ax(t+h/2)+Ba(t).
\label{eq:app_be_update}
\end{equation}
Substitution of the exponential response and division by $e^{sh/2}$ give
\begin{equation}
\left[\frac{2}{h}(1-e^{-sh/2})I-A\right]\hat{x}
=e^{-sh/2}B\hat{a}.
\end{equation}
Using $\hat{b}=C\hat{x}+D\hat{a}$ and the definition of $\Gamma_{\mathrm{dyn}}$ gives
\begin{equation}
\Gamma_{i,\mathrm{BE}}^{h/2}(s)
=D_i+e^{-sh/2}\Gamma_{i,\mathrm{dyn}}
\left(\frac{2}{h}(1-e^{-sh/2})\right).
\label{eq:app_be_half}
\end{equation}

2) TR with boundary information held over $[t,t+h]$: the corresponding update is
\begin{equation}
\begin{aligned}
x(t+h)-x(t)=\frac{h}{2}A[x(t)+x(t+h)]+hBa(t).
\end{aligned}
\label{eq:app_tr_update}
\end{equation}
Substituting the exponential response and rearranging yield
\begin{equation}
\left[\frac{2}{h}\frac{e^{sh}-1}{e^{sh}+1}I-A\right]\hat{x}
=\frac{2}{1+e^{sh}}B\hat{a}.
\end{equation}
Hence, the numerical reflection function is
\begin{equation}
\Gamma_{i,\mathrm{TR}}^{h}(s)
=D_i+\frac{2}{1+e^{sh}}\Gamma_{i,\mathrm{dyn}}
\left(\frac{2}{h}\frac{e^{sh}-1}{e^{sh}+1}\right).
\label{eq:app_tr_full}
\end{equation}

3) Two BE half-steps with unchanged boundary information: let $H_i=(I-hA_i/2)^{-1}$. In local CDA, both half-steps of region~\regionmark{2} use the input received at $t$. Omitting the subscript, the two updates are
\begin{equation}
\begin{aligned}
x(t+h/2)&=Hx(t)+\frac{h}{2}HBa(t),\\
x(t+h)&=Hx(t+h/2)+\frac{h}{2}HBa(t).
\end{aligned}
\end{equation}
Eliminating $x(t+h/2)$ gives
\begin{equation}
x(t+h)=H^2x(t)+\frac{h}{2}(H^2+H)Ba(t).
\end{equation}
Substituting the exponential response gives $(e^{sh}I-H^2)\hat{x}=(h/2)(H^2+H)B\hat{a}$. The numerical reflection function at the sampling interval $h$ is thus
\begin{equation}
\begin{aligned}
\Gamma_{i,\mathrm{BE,F}}^{h}(s)=D_i+\frac{h}{2}C_i
(e^{sh}I-H_i^2)^{-1}(H_i^2+H_i)B_i.
\end{aligned}
\label{eq:app_be_frozen}
\end{equation}

Assume that $\tau$ is an integer multiple of $h$, so the delayed samples in either calculation are available without interpolation. A sampled exponential traveling wave retains the propagation factor $e^{-s\tau}$ in both cases. Accordingly, the characteristic equations without and with global CDA are, respectively,
\begin{equation}
\begin{aligned}
1-\Gamma_{1,\mathrm{TR}}^{h}(s)\Gamma_{2,\mathrm{BE,F}}^{h}(s)e^{-2s\tau}&=0,\\
1-\Gamma_{1,\mathrm{BE}}^{h/2}(s)\Gamma_{2,\mathrm{BE}}^{h/2}(s)e^{-2s\tau}&=0.
\end{aligned}
\label{eq:app_local_global_characteristic}
\end{equation}

For region~\regionmark{1}, expand \eqref{eq:app_be_half} and \eqref{eq:app_tr_full} about $h=0$ using
\begin{equation}
\begin{aligned}
e^{-sh/2}&=1-\frac{sh}{2}+O(h^2),\\
\frac{2}{h}(1-e^{-sh/2})&=s-\frac{h}{4}s^2+O(h^2),\\
\frac{2}{1+e^{sh}}&=1-\frac{sh}{2}+O(h^2),\\
\frac{2}{h}\frac{e^{sh}-1}{e^{sh}+1}&=s+O(h^2).
\end{aligned}
\end{equation}
Taylor expansion of $\Gamma_{i,\mathrm{dyn}}$ at $s$ then yields
\begin{equation}
\begin{aligned}
\Gamma_{i,\mathrm{BE}}^{h/2}(s)
&=\Gamma_i(s)-\frac{h}{2}s\Gamma_{i,\mathrm{dyn}}(s)\\
&\quad-\frac{h}{4}s^2\Gamma_i'(s)+O(h^2),\\
\Gamma_{i,\mathrm{TR}}^{h}(s)
&=\Gamma_i(s)-\frac{h}{2}s\Gamma_{i,\mathrm{dyn}}(s)+O(h^2).
\end{aligned}
\end{equation}
Their difference for region~\regionmark{1} is therefore
\begin{equation}
\Gamma_{1,\mathrm{BE}}^{h/2}(s)-\Gamma_{1,\mathrm{TR}}^{h}(s)
=-\frac{h}{4}s^2\Gamma_1'(s)+O(h^2).
\label{eq:app_1_total}
\end{equation}

For region~\regionmark{2}, \eqref{eq:app_be_update} also gives $\Gamma_{\mathrm{BE}}^{h/2}=D+(h/2)C(e^{sh/2}I-H)^{-1}HB$. Using the identity
\begin{equation}
(e^{sh/2}I-H)^{-1}
=(e^{sh}I-H^2)^{-1}(e^{sh/2}I+H),
\end{equation}
the difference from \eqref{eq:app_be_frozen} is
\begin{equation}
\begin{aligned}
\Gamma_{\mathrm{BE}}^{h/2}-\Gamma_{\mathrm{BE,F}}^h
&=\frac{h}{2}C(e^{sh}I-H^2)^{-1}\\
&\quad\cdot(e^{sh/2}-1)HB.
\end{aligned}
\end{equation}
Since $H=I+hA/2+O(h^2)$, $e^{sh}I-H^2=h(sI-A)+O(h^2)$, and $e^{sh/2}-1=sh/2+O(h^2)$, the difference for region~\regionmark{2} becomes
\begin{equation}
\begin{aligned}
\Gamma_{2,\mathrm{BE}}^{h/2}(s)-\Gamma_{2,\mathrm{BE,F}}^{h}(s)
&=\frac{h}{4}sC_2(sI-A_2)^{-1}B_2+O(h^2)\\
&=\frac{h}{4}s[\Gamma_2(s)-D_2]+O(h^2).
\end{aligned}
\label{eq:app_2_total}
\end{equation}
Equations \eqref{eq:app_1_total} and \eqref{eq:app_2_total} are the direct comparison of the two actual calculation modes. For intermittent CDA with the same prescribed activation sequence, the fraction of intervals using these updates is $\nu_{\rm CDA}h$. For a simple mode without resonance with the activation sequence, first-order modal averaging retains the mean of the perturbation; thus the leading-order terms are multiplied by $\nu_{\rm CDA}h$. This yields \eqref{eq:region_exchange_average}.

To obtain the modal shift, first define the closed-loop characteristic equation
\begin{equation}
    F(s)=1-\Gamma_1(s)\Gamma_2(s)e^{-2s\tau}.
\end{equation}
For a simple root $\lambda$ of $F$, the perturbed root satisfies $F(\lambda)+F'(\lambda)\Delta\lambda+\Delta F(\lambda)\approx0$. Since $\Gamma_1(\lambda)\Gamma_2(\lambda)e^{-2\lambda\tau}=1$, the product rule gives
\begin{equation}
\begin{aligned}
\Delta F(\lambda)&\approx-\frac{\Delta\Gamma_1(\lambda)}{\Gamma_1(\lambda)}
-\frac{\Delta\Gamma_2(\lambda)}{\Gamma_2(\lambda)},\\
F'(\lambda)&=2\tau-\frac{\Gamma_1'(\lambda)}{\Gamma_1(\lambda)}
-\frac{\Gamma_2'(\lambda)}{\Gamma_2(\lambda)}.
\end{aligned}
\end{equation}
Substituting \eqref{eq:region_exchange_average} into $\Delta\lambda=-\Delta F(\lambda)/F'(\lambda)$ gives \eqref{eq:region_eigenvalue_shift} and \eqref{eq:region_K}. In terms of the driving-point impedances, differentiation of \eqref{eq:region_reflection} gives
\begin{equation}
\frac{\Gamma_i'(s)}{\Gamma_i(s)}
=\frac{2Z_0Z_i'(s)}{Z_i^2(s)-Z_0^2},\quad
\frac{\Gamma_i(s)-D_i}{\Gamma_i(s)}
=1-D_i\frac{Z_i(s)+Z_0}{Z_i(s)-Z_0}.
\label{eq:region_K_impedance}
\end{equation}
For the lossless case $Z_i(\mathrm{j}\omega)=\mathrm{j}X_i(\omega)$, $Z_i'(\mathrm{j}\omega)=X_i'(\omega)$. Hence, the first identity gives $-\Gamma_i'(\mathrm{j}\omega)/\Gamma_i(\mathrm{j}\omega)=\tau_{g,i}$, as in \eqref{eq:region_group_delay}. Since $|\Gamma_i|=1$, $1/\Gamma_i=\Gamma_i^*$ on the imaginary axis. Multiplying the numerator and denominator of \eqref{eq:region_reflection} by $Z_0-\mathrm{j}X_i$ gives
\begin{equation}
\Gamma_i(\mathrm{j}\omega)=
\frac{X_i^2-Z_0^2+\mathrm{j}2Z_0X_i}{Z_0^2+X_i^2}.
\end{equation}
It follows that
\begin{equation}
\Im\frac{\Gamma_i-D_i}{\Gamma_i}
=D_i\Im\Gamma_i=\frac{2D_iZ_0X_i}{Z_0^2+X_i^2}.
\end{equation}
Using these identities in \eqref{eq:region_K} gives \eqref{eq:region_ImK}.

To establish its bound, recall the Foster expansion of a lossless passive LC driving-point reactance:
\begin{equation}
X(\omega)=L_\infty\omega-\frac{c_0}{\omega}
+\sum_k\frac{c_k\omega}{\omega_k^2-\omega^2},
\end{equation}
where $L_\infty,c_0,c_k\geq0$. Each term has a nonnegative derivative. For the first two terms, $|X_k|=\omega X_k'$. For each resonant term and $\omega>0$ away from its pole,
\begin{equation}
\begin{aligned}
\left|\frac{c_k\omega}{\omega_k^2-\omega^2}\right|
&=\frac{c_k\omega|\omega_k^2-\omega^2|}{(\omega_k^2-\omega^2)^2}\\
&\leq\frac{c_k\omega(\omega_k^2+\omega^2)}{(\omega_k^2-\omega^2)^2}
=\omega X_k'(\omega).
\end{aligned}
\end{equation}
Summation and the triangle inequality give $|X(\omega)|\leq\omega X'(\omega)$. Since $|D_2|=1$,
\begin{equation}
\left|\frac{2D_2Z_0X_2}{Z_0^2+X_2^2}\right|
\leq\frac{2Z_0\omega X_2'}{Z_0^2+X_2^2}
=\omega\tau_{g,2}.
\end{equation}
Substituting this inequality into \eqref{eq:region_ImK}, using $\tau_{g,1},\tau_{g,2}\geq0$ and $\tau>0$, establishes \eqref{eq:region_ImK_bound}.

Finally, let $K(\lambda)=K_r+\mathrm{j}K_i$. From \eqref{eq:region_eigenvalue_shift},
\begin{equation}
\Delta\sigma\approx\frac{\nu_{\rm CDA}h^2}{4}(\sigma K_r-\omega K_i),\quad
\Delta\omega\approx\frac{\nu_{\rm CDA}h^2}{4}(\omega K_r+\sigma K_i).
\end{equation}
Differentiating $\zeta=-\sigma/\omega_n$, where $\omega_n=(\sigma^2+\omega^2)^{1/2}$, gives
\begin{equation}
\begin{aligned}
\Delta\zeta\approx\frac{-\omega^2\Delta\sigma+\sigma\omega\Delta\omega}{\omega_n^3}\approx\frac{\nu_{\rm CDA}h^2}{4}\frac{\omega}{\omega_n}
\Im K(\lambda).
\end{aligned}
\end{equation}
Evaluating the latter coefficient at $\lambda=\mathrm{j}\omega$ for the lossless approximation and using \eqref{eq:region_ImK_bound} and $\omega/\omega_n\leq1$ yields \eqref{eq:region_zeta_bound}.

\section{Network Calculation of the Conditional Power-Angle Characteristic}
\label{app:network_pd}
For each rotor angle $\delta$ and specified converter injection $(P_c,Q_c)$, the PCC voltage $\mathbf v$ is obtained from the network current-balance equation. The generator internal voltage components are frozen as $E_d=\gamma_d e_q^\prime+(1-\gamma_d)\psi_d^{\prime\prime}$ and $E_q=-\gamma_q e_d^\prime+(1-\gamma_q)\psi_q^{\prime\prime}$, with $\gamma_d=1/3$ and $\gamma_q=1/4$. Define
\begin{equation}\begin{gathered}
J=\begin{bmatrix}0&1\\-1&0\end{bmatrix},\quad
\mathbf e_i=\begin{bmatrix}-E_q\\E_d\end{bmatrix},\quad
\mathbf e_g(\delta)=(I\cos\delta+J\sin\delta)\mathbf e_{g0},\\
Z_g=\begin{bmatrix}
r_a+R_g&-(X_g+x_q^{\prime\prime})\\
X_g+x_d^{\prime\prime}&r_a+R_g
\end{bmatrix},\quad
Z_0=\begin{bmatrix}R_0&-X_0\\X_0&R_0\end{bmatrix},\\
\mathbf i_g=Z_g^{-1}(\mathbf e_i-\mathbf v),\qquad
\mathbf j_c=\frac{2(P_cI+Q_cJ)\mathbf v}{\mathbf v^{\mathsf T}\mathbf v},\\
(Z_g^{-1}+Z_0^{-1})\mathbf v-Z_g^{-1}\mathbf e_i
-Z_0^{-1}\mathbf e_g(\delta)-\mathbf j_c=\mathbf 0.
\end{gathered}
\label{eq:appendix_network_pd}
\end{equation}
After solving for $\mathbf v$ and $\mathbf i_g=[i_d,i_q]^{\mathsf T}$, the quasi-steady stator electromagnetic power at $\omega=1$ is evaluated as
\begin{equation}P_e(\delta;P_c,Q_c,\xi)
=\frac{1}{2}\left[
E_di_q-E_qi_d+
(x_q^{\prime\prime}-x_d^{\prime\prime})i_di_q
\right],
\label{eq:appendix_pe}
\end{equation}
where $\xi$ collects the frozen generator internal states. The network parameters are $R_0+\mathrm{j}X_0=0.006+\mathrm{j}0.25$ p.u. and $R_g+\mathrm{j}X_g=0.005+\mathrm{j}0.10$ p.u.; the generator parameters are $r_a=0.0025$, $x_d^{\prime\prime}=0.20$, and $x_q^{\prime\prime}=0.25$ p.u. All quantities use a 100-MVA base. The converter injection is measured at the PCC and includes the converter-side branch and filter.


\end{document}